\documentclass{aa}

\usepackage{txfonts} 
\usepackage{graphicx}
\usepackage{amsmath} 
\usepackage{booktabs} 
\usepackage{array}
\usepackage{tabularx}
\usepackage{xspace}
\usepackage{xcolor} 
\definecolor{darkgreen}{rgb}{0.0, 0.5, 0.0}
\usepackage[colorlinks=true,linkcolor=red,citecolor=darkgreen,urlcolor=blue]{hyperref}

\newcommand{\kmps}{\mathrm{km\,s^{-1}}} 
 
\newcommand{\msun}{\mathrel{\mathrm{M}_\odot}}

\newcommand{\mocca}{\textsc{MOCCA}\xspace}
\newcommand{\bse}{\textsc{BSE}\xspace}
\newcommand{\sse}{\textsc{SSE}\xspace}
\newcommand{\compas}{\textsc{COMPAS}\xspace}
\newcommand{\sevn}{\textsc{SEVN}\xspace}
\newcommand{\cmc}{\textsc{CMC}\xspace}
\newcommand{\nbodygpu}{\textsc{NBODY6++GPU}\xspace}

\newcommand{\startrack}{\textsc{StarTrack}\xspace}

\newcommand{\fewbody}{\textsc{Fewbody}\xspace}

\newcommand{\model}[2]{\ensuremath{\mathcal{M}^{#1}_{#2}}}
\newcommand{\mRef}{\ensuremath{\mathcal{M}_\mathrm{ref}}\xspace}
\newcommand{\mWo}{\model{W_0}{7}\xspace}
\newcommand{\mFb}{\model{f_\mathrm{b}}{0.1}\xspace}
\newcommand{\mRg}{\model{R_\mathrm{G}}{8}\xspace}
\newcommand{\mZlo}{\model{Z}{0.0002}\xspace}
\newcommand{\mZhi}{\model{Z}{0.006}\xspace}
\newcommand{\mKick}{\model{v_\mathrm{k}}{\mathrm{H05}}\xspace}
\newcommand{\mKap}{\model{\kappa}{0.025}\xspace}
\newcommand{\mTau}{\model{\tau}{3}\xspace}
\newcommand{\mPo}{\model{P_0}{\mathrm{FK06}}\xspace}
\newcommand{\mBo}{\model{B_0}{\mathrm{FK06}}\xspace}
\newcommand{\mWind}{\model{\mathrm{wind}}{0}\xspace}

\titlerunning{Pulsars in Globular Clusters}
\authorrunning{Wiktorowicz et al.}

\begin{document}

\title{Pulsars in Globular Clusters} 
\author{Grzegorz Wiktorowicz\inst{1,2}\thanks{E-mail: gwiktoro@camk.edu.pl}, Debatri Chattopadhyay\inst{3}, Mirek Giersz\inst{2}, Abbas Askar\inst{2}, Lucas Hellstr\"om\inst{2}, Renuka Pechetti\inst{2}, \and Arthur Silva Magalh\~{a}es\inst{2}}  
\institute{      
    Astronomical Observatory of the University of Warsaw, Al. Ujazdowskie 4, 00-478 Warsaw, Poland   
    \and    
    Nicolaus Copernicus Astronomical Center, Polish Academy of Sciences, Bartycka 18, 00-716 Warsaw, Poland   
    \and   
Department of Physics \& Astronomy, Texas Tech University, Lubbock, TX 79409, USA
} 
\date{Accepted XXX. Received YYY; in original form ZZZ}

\abstract{Millisecond pulsars (MSPs) in globular clusters (GCs) trace both binary evolution and the dynamics of their host clusters. Modelling them requires following the spin and magnetic field of neutron stars (NSs) within a cluster-evolution code.}
{We implement pulsar spin and magnetic-field evolution in the Monte Carlo code \mocca and quantify how the predicted NS and MSP populations respond to the cluster environment and to the pulsar-physics inputs.}
{We model dipole spin-down, field decay, and accretion-driven field burial and spin-up. We evolve five realisations of each of twelve two-population cluster models and assess radio activity in post-processing.}
{Only 3.3\,\% of NSs in the reference model are recycled, more than half in mergers. At 10\,Gyr the cluster holds $8^{12}_{5}$ MSPs, fewer than half radio-active for each death line tested. The denser model recycles 1.6 times as many NSs, and the low-binarity model about a fifth as many. Reducing the burial mass scale sixfold raises the MSP count almost fivefold. Higher birth fields reduce it about twelvefold, and neglecting spin-up and field burial by captured winds in detached binaries lowers it by about 40\,\%. NSs concentrate in the core after most black holes are lost. Long, conservative mass transfer from intermediate-mass donors produces sub-millisecond pulsars of 2--3\,$\msun$ (10\,\% of reference-model MSPs at 10\,Gyr).}
{The predicted MSP numbers depend as much on the poorly constrained field burial and birth fields as on the cluster environment. The accretion efficiency and the maximum NS mass must be constrained, and companion ablation added, before model MSP populations can be compared with the observed ones.}


\maketitle

\section{Introduction} \label{sec:intro}

Globular clusters (GCs) host a remarkable overabundance of millisecond pulsars (MSPs) relative to the Galactic field. More than 370 pulsars, the large majority of them MSPs, are now known in 46 Galactic GCs\footnote{Census maintained by P.~Freire, \url{https://www3.mpifr-bonn.mpg.de/staff/pfreire/GCpsr.html}, accessed 11 November 2026.} \citep[see][for a review]{Bagchi2512}, many of them found in recent surveys with MeerKAT and the uGMRT \citep[e.g.][]{Ridolfi2106,Padmanabh2403,Das2502}. They make up more than a third of all known Galactic MSPs \citep{Manchester0504}. This overabundance, which scales with the stellar encounter rate of each cluster \citep{Hui1003,VerbuntFreire1401}, reflects the dense cores of GCs, where exchange interactions, tidal captures and three-body encounters assemble binaries and give neutron stars (NSs) far more recycling opportunities than in the Galactic field \citep[e.g.][]{Sigurdsson9508,Rasio0003,Pooley0307,Ivanova0805,Ye2019}. Because typical natal kicks exceed the escape speed of a GC, the retention of NSs is itself a problem: it favours NSs formed in massive binaries \citep{Pfahl0207,Podsiadlowski0409,Ivanova0805}, which may later be exchanged into binaries with intermediate-mass stars and recycled in intermediate-mass X-ray binaries \citep{Davies9811}.

Pulsars are rapidly rotating, highly magnetised NSs that emit beams of electromagnetic radiation detectable as periodic pulses \citep{Hewish6802,Ostriker1969}. MSPs are recycled pulsars spun up to millisecond periods through accretion of mass and angular momentum from a binary companion \citep{Alpar8212,Radhakrishnan8212,Bhattacharya91,TaurisVanDenHeuvel2006}. The recycling process simultaneously buries the NS surface magnetic field, producing the characteristic low-field ($B \sim 10^4$--$10^5$\,T, i.e.\ $10^8$--$10^9$\,G\footnote{We use SI units throughout; $1\,\mathrm{T}=10^4\,\mathrm{G}$.}), short-period ($P \lesssim 30$\,ms) objects observed as MSPs. Modelling this process requires following the coupled evolution of spin and field through isolated spin-down, crustal field decay, and spin-up and field burial during Roche-lobe overflow (RLOF) and common envelope (CE) evolution \citep{Ivanova1302,Chattopadhyay2005,Sgalletta2312,Song2509}.

Detailed pulsar evolution prescriptions of this kind have been developed and validated against the observed Galactic double neutron star (DNS) and canonical pulsar populations with the binary population synthesis codes \compas \citep{Chattopadhyay2005,Chattopadhyay2107,Song2509} and \sevn \citep{Sgalletta2312}, following earlier models with \bse \citep{Kiel2008} and \startrack \citep{Oslowski2011}. \citet{Chattopadhyay2005} identified the field-decay timescale ($\tau$, best fit $\approx1000$\,Myr) and the accretion mass scale for field burial ($\kappa$, best fit $\approx0.02\,M_\odot$) as the dominant model uncertainties. \citet{Chattopadhyay2510a,Chattopadhyay2510b} later added, among other refinements, a field-dependent decay timescale after recycling, which we adopt (Sect.~\ref{sec:Bburial}).

Applying such prescriptions within a dynamical cluster model is more challenging. Direct $N$-body models are expensive: the only one with the pulsar prescriptions above is an M71-like cluster, so far evolved for 20\,Myr \citep{Song2511}; the missing pulsar physics of $N$-body cluster models has been identified as a gap \citep{Rah2602c}, and a pulsar subroutine for \nbodygpu\ has been validated in stand-alone tests \citep{Rah2611}. Monte Carlo codes such as \mocca \citep{Giersz9808,Hypki1302,Giersz2013,Hypki2212} and \cmc \citep{Kremer1911,Rodriguez2202} evolve realistic GC models over a Hubble time at a fraction of this cost. The \cmc models follow the NS spin and field with a single decay timescale and a field-burial law that depends on the accreted mass \citep{Ye2019,Ye2207}; \mocca, however, has so far not evolved the spin and magnetic field of NSs \citep[see][]{Kamlah2204}.

In this paper we present the first implementation of detailed pulsar evolution physics (spin-down, magnetic field decay, accretion-driven spin-up and field burial) within \mocca, following \citet{Chattopadhyay2005} with the field-dependent decay timescale of \citet{Chattopadhyay2510b}; radio detectability is evaluated in post-processing. We apply this framework to a grid of two-population GC models built around a reference cluster, varying the central density, tidal field, binary fraction, metallicity, natal kicks and the pulsar parameters one at a time, and ask: how do modern pulsar evolution models affect the predicted MSP population in clusters of varying properties?

\section{Modelling Pulsar Spin and Magnetic Field Evolution} \label{sec:physics}

The pulsar evolution is governed by the spin period $P$ and the surface dipole magnetic field $B$ of a magnetic dipole rotating in vacuum \citep{Ostriker1969,Goldreich1969}. Our prescriptions for the birth properties, isolated spin-down, and accretion-driven spin-up and field burial follow those developed for Galactic field binaries with \compas \citep{Stevenson1704,VignaGomez1812,Chattopadhyay2005,Chattopadhyay2107} and \sevn \citep{Sgalletta2312}; their fiducial values are listed in Table~\ref{tab:pulsar_params}.

\subsection{Birth Properties} \label{sec:birth}

Each NS, born in a supernova or an accretion-induced collapse (AIC), is assigned a birth spin period $P_0$ and surface field $B_0$. These cannot yet be predicted from the progenitor properties, so they are drawn from empirical distributions constrained by young radio pulsars.

Our reference model draws $\log B_0$ uniformly between $10^{6}$ and $10^{9}$\,T, a range consistent with the fields of young pulsars \citep{Manchester0504} and one of the birth distributions tested by \citet{Chattopadhyay2005}. This places more NSs at low fields (median $3\times10^{7}$\,T) than the \compas default, which draws $B_0$ uniformly over the same range \citep[median $5\times10^{8}$\,T;][]{Chattopadhyay2005,Song2509}. We also test the log-normal distribution of \citet{FaucherGiguere2006}, with mean $\log_{10}(B_0/\mathrm{T}) = 8.65$ and standard deviation $0.55$, derived from a population synthesis of the Galactic radio pulsars. It was calibrated for an orthogonal rotator, whereas we use an inclination angle $\alpha=0.5$\,rad; the consequences are discussed in Sect.~\ref{sec:disc_alpha}.

In our reference model we draw the birth spin period uniformly between $10$ and $100$\,ms \citep[cf.][]{Chattopadhyay2005,Sgalletta2312,Song2509}. In \mPo\ we instead draw it from the Gaussian distribution of \citet{FaucherGiguere2006}, rejecting non-positive periods.

The moment of inertia entering the spin equations is computed from the equation-of-state-insensitive relation \citep{Lattimer2005} 

\begin{equation}   
\begin{split}
    I = {}&(0.237 \pm 0.008)\,M_\mathrm{NS} R_\mathrm{NS}^2 \\
        &\times\left[1 + 4.2\,\frac{M_\mathrm{NS}}{M_\odot}\frac{\mathrm{km}}{R_\mathrm{NS}}              
        + 90\left(\frac{M_\mathrm{NS}}{M_\odot}\frac{\mathrm{km}}{R_\mathrm{NS}}\right)^4\right],   
\end{split}
\label{eq:MoI}   % cf. Eq.~5 in Song et al. (2025a); Eq.~3 in Song et al. (2025b) 
\end{equation} 

\noindent where $M_\mathrm{NS}$ and $R_\mathrm{NS}$ are the NS mass and radius, respectively; $I$ is constrained from pulsar measurements \citep{Bejger0512}.

\subsection{Isolated Spin-Down Evolution} \label{sec:spindown}

Without accretion, a pulsar spins down by magnetic-dipole radiation; for a dipole rotating in vacuum, the angular frequency $\Omega = 2\pi/P$ evolves as \citep{Ostriker1969,Chattopadhyay2005} 
\begin{equation}
\dot{\Omega} = -\frac{8\pi B^2 R_\mathrm{NS}^6 \sin^2\!\alpha}{3\mu_0 c^3 I}\,\Omega^3,   \label{eq:spindown}   % cf. Eq.~4 in Chattopadhyay et al. (2025b)
\end{equation}

\noindent where $R_\mathrm{NS}$ is the NS radius, $\alpha$ the inclination between the spin and magnetic axes, $\mu_0$ the vacuum permeability, $c$ the speed of light and $I$ the moment of inertia. This corresponds to a braking index $n=3$; young pulsars mostly show $n\approx0.9$--$2.8$ \citep{Lyne1501}, but recycled MSPs are consistent with dipolar braking \citep{Kiziltan2010}, and we adopt $n=3$ as most population synthesis studies do \citep[e.g.][]{Chattopadhyay2005,Sgalletta2312}.

The period derivative follows as
\begin{equation}  
\dot{P} = \frac{32\pi^3 R_\mathrm{NS}^6 B^2 \sin^2\!\alpha}{3 \mu_0 c^3 I P}.   
\label{eq:Pdot}   % SI form; Gaussian form 8 pi^2 R^6 B^2 sin^2(alpha)/(3 c^3 I P) as in Eq.~4 of Song et al. (2025a), Eq.~2 of Song et al. (2025b)
\end{equation}

\subsubsection{Magnetic Field Decay} \label{sec:Bdecay}

The NS surface field is expected to decay through Ohmic dissipation in the crust, enhanced by Hall drift \citep{Goldreich1992,KonarBhattacharya1997,Vigano2013,Igoshev2021}, and younger pulsars indeed tend to have stronger fields than older ones \citep{Ostriker1969,Igoshev2014}. Following the standard approach of binary population synthesis \citep[e.g.][]{Kiel2008,Oslowski2011,Chattopadhyay2005}, we model the magnetic field as decaying exponentially with time: 

\begin{equation}  
B(t) = (B_0 - B_\mathrm{min})\,e^{-t/\tau} + B_\mathrm{min},   
\label{eq:Bdecay}   % cf. Eq.~3 in Song et al. (2025a); Eq.~1 in Song et al. (2025b) 
\end{equation} 

\noindent where $\tau$ is the decay timescale and $B_\mathrm{min}$ a floor at which decay halts, because the high conductivity of the cold inner crust freezes the remaining field \citep{ZhangKojima2006}. We adopt $B_\mathrm{min} = 10^4$\,T \citep{ZhangKojima2006}, consistent with the residual fields of recycled MSPs \citep{Bhattacharya91,Cumming0407}.

The decay timescale $\tau$, the main free parameter for non-recycled pulsars, is highly uncertain: estimates range from below 1\,Myr \citep{Dirson2022} through a few Myr \citep{Oslowski2011} and 1--10\,Myr \citep{Graber2024,ShiNg2024} to 2\,Gyr \citep{Kiel2008} or no decay \citep{FaucherGiguere2006}; fits to the canonical pulsars allow both $\sim1$ and $\gtrsim500$\,Myr \citep{Song2509}, and the \compas calibration against the Galactic DNSs favours $\tau\approx1000$\,Myr \citep{Chattopadhyay2005}. We test $\tau=1$ and 3\,Gyr (Sect.~\ref{sec:grid}). For $\tau\lesssim10$\,Myr the field would decay before the NS spins down appreciably (Eq.~\ref{eq:P_analytic}), so NSs born with $P_0\lesssim20$\,ms and $B_0\lesssim3\times10^{7}$\,T would remain radio-quiet MSPs for a Hubble time, likely outnumbering the recycled ones; our finding that the MSPs at 10\,Gyr are recycled (Sect.~\ref{sec:res_recycling}) assumes $\tau$ of order 1\,Gyr or longer.

\subsubsection{Analytic Solution for the Spin Period} \label{sec:P_analytic}

Integrating Eq.~(\ref{eq:Pdot}) with Eq.~(\ref{eq:Bdecay}) over a time step $t$ gives\footnote{Eq.~(6) of \citet{Chattopadhyay2005} lacks the factor of 2 in front of the bracket owing to a typesetting error; the arXiv version and the original code use the correct form (our Eq.~\ref{eq:P_analytic}).}:

\begin{equation}   
\begin{split}
P_\mathrm{f}^2 = {}&P_\mathrm{i}^2    
+ \frac{64\pi^3 R_\mathrm{NS}^6 \sin^2\!\alpha}{3 \mu_0 c^3 I} \\
&\times\left[B_\mathrm{min}^2\,t        
- \tau B_\mathrm{min}(B_\mathrm{f} - B_\mathrm{i})        
- \frac{\tau}{2}(B_\mathrm{f}^2 - B_\mathrm{i}^2)\right], 
\end{split}
\label{eq:P_analytic}   % cf. Eq.~6 in Song et al. (2025a); Eq.~4 in Song et al. (2025b) 
\end{equation} 

\noindent where the subscripts i and f denote the beginning and end of the time step; this closed form avoids sub-cycling within a \mocca\ time step.

We fix the inclination angle between the spin and magnetic axes at $\alpha=0.5$\,rad ($\approx29^\circ$; Table~\ref{tab:pulsar_params}). Because $\alpha$ enters Eqs.~(\ref{eq:spindown})--(\ref{eq:P_analytic}) only through $B\sin\alpha$, this choice is partly degenerate with the field normalisation (Sect.~\ref{sec:disc_alpha}).

\subsection{Pulsar Recycling Through Mass Transfer} \label{sec:recycling}

Mass accreted from a binary companion spins the NS up and buries its field \citep{Shibazaki1989,JahanMiri1994,ZhangKojima2006}, producing MSPs with $B \sim 10^4$--$10^5$\,T \citep{Bhattacharya91,Lorimer2008}.

\subsubsection{Spin-Up via Accretion} \label{sec:spinup}

The accretion spin-up follows the magnetically threaded disc model of \citet{GhoshLamb1979}: 

\begin{equation}  
\dot{\Omega}_\mathrm{acc} = \frac{\varepsilon\,V_\mathrm{diff}\,R_M^2\,\dot{M}_\mathrm{NS}}{I}, 
\label{eq:Omegadot_acc}   % cf. Eq.~7 in Chattopadhyay et al. (2025b); Eq.~7 in Song et al. (2025b) 
\end{equation} 

\noindent where $\varepsilon$ is an efficiency factor, $\dot{M}_\mathrm{NS}$ is the mass accretion rate onto the NS (Eddington-limited during RLOF)\footnote{Mass transferred above the Eddington rate is lost from the system \citep[see Fig.~1 of][]{Wiktorowicz1509}; spin-up and field burial use the accreted rate.}, $R_M = R_\mathrm{Alfv\acute{e}n}/2$ is the magnetospheric (magnetic) radius taken as half the Alfv\'{e}n radius \citep{Chattopadhyay2005,Song2511}

\begin{equation}  
R_\mathrm{Alfv\acute{e}n} = \left(\frac{2\pi^2 R_\mathrm{NS}^{12} B^4}{\mu_0^2 G M_\mathrm{NS} \dot{M}_\mathrm{NS}^2}\right)^{1/7},
\label{eq:Ralfven}   % SI form, as in pulsar_module.f95; Gaussian form (R^12 B^4/(8 G M Mdot^2))^(1/7) = Eq.~10 in Chattopadhyay et al. (2020); Eq.~8 of Song et al. (2025b) has the 8 in the numerator
\end{equation} 

\noindent and $V_\mathrm{diff}=\Omega_\mathrm{K}(R_M)-\Omega$ is the difference between the Keplerian angular velocity at $R_M$ and the spin angular velocity of the NS. We take $R_M=\max(R_\mathrm{NS},R_\mathrm{Alfv\acute{e}n}/2)$, so that for weak fields the disc reaches the stellar surface; this floor is our addition to the prescription of \citet{Chattopadhyay2005}. Integrating Eq.~(\ref{eq:Omegadot_acc}) over a time step at fixed $R_M$, during which the NS accretes $\Delta M_\mathrm{NS}$, gives

\begin{equation}
\Omega_\mathrm{f} = \Omega_\mathrm{K}(R_M) - \left[\Omega_\mathrm{K}(R_M)-\Omega_\mathrm{i}\right]\exp\!\left(-\frac{\varepsilon R_M^2\,\Delta M_\mathrm{NS}}{I}\right),
\label{eq:Pf_acc}
\end{equation}

\noindent which relaxes the spin towards $\Omega_\mathrm{K}(R_M)$ without overshooting it. An NS that rotates faster than $\Omega_\mathrm{K}(R_M)$ is spun down towards it while it keeps accreting; a propeller phase is not modelled (Sect.~\ref{sec:discussion}). Spins are limited to the mass-shedding limit of \bse.

The torque vanishes when $V_\mathrm{diff}=0$, i.e.\ when the corotation radius equals $R_M$, at the equilibrium period
\begin{equation}   P_\mathrm{eq} = 2\pi \sqrt{\frac{R_M^3}{GM_\mathrm{NS}}},
\label{eq:Peq}   % derived from $r_\mathrm{co} = R_M$; cf.\ \citet{GhoshLamb1979,Tauris9910}
\end{equation} which is approached through the torque rather than imposed, and which can lie in the millisecond range for weak fields and high accretion rates \citep{Tauris9910}.

In detached binaries \bse\ computes Bondi--Hoyle wind capture \citep{Hurley0202}, capped at 80\,\% of the companion's wind loss; its mean rate over the detached interval enters Eqs.~(\ref{eq:Omegadot_acc})--(\ref{eq:Pf_acc}) and the field burial (Sect.~\ref{sec:Bburial}). In \mWind\ the captured mass is still added, but the NS only spins down and its field decays secularly.

\subsubsection{Magnetic Field Burial During Accretion} \label{sec:Bburial}

Accretion-induced field decay was proposed by \citet{BisnovatyiKogan7410} and \citet{Shibazaki1989} \citep[see also][]{KonarBhattacharya1997}. Following \citet{Chattopadhyay2005} and \citet{Song2511}, we model it as an exponential in the accreted mass: 
\begin{equation}  
B(\Delta M_\mathrm{NS}) = (B_\mathrm{acc} - B_\mathrm{min})\,e^{-\Delta M_\mathrm{NS}/\kappa}       
+ B_\mathrm{min}, 
\label{eq:Bburial}   % cf. Eq.~6 in Song et al. (2025b); Eq.~8 in Chattopadhyay et al. (2025b)
\end{equation}

\noindent where $B_\mathrm{acc}$ is the field at the onset of accretion, $\Delta M_\mathrm{NS}$ is the mass accreted by the NS since then, and $\kappa$ is the accreted mass needed to bury the magnetic flux into the crust \citep{ZhangKojima2006,Chattopadhyay2005}. It is poorly constrained; population synthesis studies use $\kappa \approx 0.01$--$0.1\,M_\odot$ \citep{Chattopadhyay2005,Chattopadhyay2510b}, calibrations against the Galactic DNS population favour $\kappa\approx0.02$--$0.05\,M_\odot$ \citep[][who explored $0.01$--$0.05\,M_\odot$]{Oslowski2011,Chattopadhyay2005}, and $\kappa=0.025\,M_\odot$ is the fiducial value of the recent applications \citep{Chattopadhyay2510a,Chattopadhyay2510b}. Our reference model instead uses $\kappa = 0.15\,M_\odot$, which lies above the calibrated range, i.e.\ it buries the field less efficiently per unit of accreted mass: accreting $0.1\,\msun$ reduces $B-B_\mathrm{min}$ to 51\,\% (to 1.8\,\% for $\kappa=0.025\,\msun$). The calibrated value is tested in \mKap\ (Sect.~\ref{sec:grid}).

Because Hall drift ($t_\mathrm{Hall} \propto B^{-1}$) and Ohmic diffusion slow down as $B$ decreases, the field of a recycled MSP decays much more slowly than that of a young pulsar \citep{Vigano2013,Igoshev2015}. Following \citet{Chattopadhyay2510b}, we therefore replace $\tau$ after every accretion episode (RLOF, CE or merger) by
\begin{equation} 
\tau_r = \tau_0 \left(\frac{B_r}{B_0}\right)^{-\eta},   
\label{eq:tau_adaptive}   % cf. Eq.~6 in Chattopadhyay et al. (2025b) 
\end{equation} 

\noindent where $B_r$ is the residual surface field after accretion, $B_0$ the birth field, $\tau_0$ the pre-recycling decay timescale ($\tau$ of Eq.~\ref{eq:Bdecay}), and $\eta \approx 1$ \citep{Sengupta1997,GeppertRheinhardt2002,Vigano2013,Chattopadhyay2510b}. With $\eta=1$, an NS born with $10^{8}$\,T and buried to $10^{4}$\,T decays $10^{4}$ times more slowly than before recycling, so the field of recycled pulsars is practically frozen.

\subsubsection{Common Envelope Evolution} \label{sec:CE}

How much mass an NS engulfed in a CE accretes is uncertain \citep{MacLeod2015,Chattopadhyay2005}. We estimate it with the fit of \citet{Chattopadhyay2005} to the results of \citet{MacLeod2015}, linear in the radius of the giant companion at CE onset with mass-dependent coefficients and limited to 0.04--$0.1\,M_\odot$; it buries the field via Eq.~(\ref{eq:Bburial}) and adds the Keplerian angular momentum at the NS surface, $\Delta M_\mathrm{NS}\sqrt{GM_\mathrm{NS}R_\mathrm{NS}}$. The prescription applies to an NS present at CE onset whose binary survives the CE; a CE that ends in coalescence is treated as a merger (Sect.~\ref{sec:mergers}), and an NS born in the event receives no update. The CE is brief and the infalling matter may be too chaotic to transfer angular momentum efficiently \citep{Benensohn1997,Oslowski2011}, so the CE spin-up is uncertain. Alternative prescriptions, such as no accretion during CE \citep{Chattopadhyay2005} or disc accretion as in RLOF \citep{Song2511}, are not explored here (Sect.~\ref{sec:discussion}).

\subsubsection{Mergers} \label{sec:mergers}

In a merger with a non-degenerate star or a white dwarf, including a CE that ends in coalescence, the unstable mass transfer from a white dwarf and a collision in a dynamical encounter, an NS retains at most $0.1\,M_\odot$ of the companion. The retained mass buries the field according to Eq.~(\ref{eq:Bburial}), resets the decay timescale according to Eq.~(\ref{eq:tau_adaptive}), and adds the Keplerian angular momentum at the NS surface. The separate compact-merger prescription in \bse\ gives a BH for an NS merging with another NS or a BH, even if the combined mass of two NSs is below the adopted maximum NS mass.

\subsection{Radio Pulsar Detectability and the Death Line} \label{sec:deathline}

A pulsar stops emitting radio waves when its field can no longer sustain pair production in the magnetosphere \citep{Bhattacharya91}. As the \compas-based studies \citep{Chattopadhyay2005,Song2509}, we adopt the death lines of \citet{Rudak1994}: 
\begin{align}  
\log_{10}\dot{P} &= 3.29\,\log_{10} P - 16.55, \label{eq:death1}\\  
\log_{10}\dot{P} &= 0.92\,\log_{10} P - 18.65. \label{eq:death2}   % cf. Eqs.~7--8 in Song et al. (2025a) 
\end{align} 

\noindent The first line is the canonical death line ($\dot{P}\propto P^{3.29}$, close to the constant $B/P^2$ line of dipolar curvature-radiation pair production), and the second is a shallower line that bounds the millisecond pulsars. Following \citet{Chattopadhyay2005}, a pulsar is declared radio-dead when it lies below the second line or when its radio efficiency exceeds a threshold (see below). The lines are model dependent: pulsars are expected to die in a ``death valley'' whose position depends on the field geometry, the acceleration model and the equation of state \citep{ChenRuderman1993,Zhang0001,Beskin2207}; alternatives are tested in Appendix~\ref{sec:disc_deathline}. Both criteria are applied in post-processing and do not affect the evolution.

To avoid an artificial pile-up of systems at the death-line boundary, we additionally apply the radio-efficiency criterion of \citet{Szary2014}: a pulsar is declared radio-dead when its radio efficiency $\xi = L_\mathrm{radio}/\dot{E}$ exceeds a threshold $\xi_\mathrm{max}$, where $\dot{E} = 4\pi^2 I P^{-3} \dot{P}$ is the spin-down luminosity. Following \citet{Chattopadhyay2005,Song2509}, we adopt $\xi_\mathrm{max} = 0.01$. The radio luminosity is $L_\mathrm{radio}\simeq7.4\times10^{20}\,(L_{1400}/\mathrm{mJy\,kpc^2})$\,W \citep{Szary2014}, where the pseudo-luminosity $L_{1400}$ is drawn independently of $P$ and $\dot{P}$ from $\log(L_{1400}/\mathrm{mJy\,kpc^2})\sim\mathcal{N}(0.5,1.0)$, truncated to $[-3,4]$ \citep{Chattopadhyay2005}.

\section{Methodology} \label{sec:mocca}

\label{sec:grid}
\mocca\ (MOnte Carlo Cluster simulAtor) is a Monte Carlo code for the evolution of star clusters based on H\'enon's method \citep{Hypki1302,Giersz2013}, with stellar and binary evolution from \sse/\bse\ \citep{Hurley0007,Hurley0202}.

\begin{table*}
\centering
\caption{Model grid. Each variant differs from \mRef\ in one input (\mFb\ also in the binary distributions, Sect.~\ref{sec:grid}). The superscript of $\mathcal{M}$ gives the varied quantity and the subscript its new value ($\tau$ in Gyr; H05: \citealt{Hobbs0507}; FK06: \citealt{FaucherGiguere2006}). The last two columns give the median and range over the five seeds (Sect.~\ref{sec:grid}). $t_\mathrm{diss}$ is the time at which fewer than 1000 objects remain bound (``$>15$'' if the model reaches 15\,Gyr) and $M_{10}$ the bound mass at 10\,Gyr.}
\label{tab:grid_models}
\setlength{\tabcolsep}{3pt}
\begin{tabular}{llllcc}
\hline\hline
Model & Change w.r.t.\ \mRef & Probes & Motivation & $t_\mathrm{diss}$ [Gyr] & $M_{10}$ [$10^4\msun$] \\
\hline
\mRef & -- & reference & \citet{Hypki2501} & $>15$ & $12^{14}_{10}$ \\
\multicolumn{6}{l}{\textit{Cluster structure, tidal field and binaries}} \\
\mWo & $W_{0,\mathrm{FG}}=7$ & density, $\Gamma$ & \citet{VerbuntFreire1401} & $>15$ & $20.7^{20.9}_{20.5}$ \\
\mRg & $R_\mathrm{G}=8$\,kpc, same $r_\mathrm{h}$ & tidal field & \citet{Hypki2501} & $>15$ & $33.8^{34.0}_{33.5}$ \\
\mFb & $f_\mathrm{b}=0.1$, same mass & primordial hosts & -- & $10.4^{>15}_{9.4}$ & $7^{11}_{5}{}^{\dagger}$\tablefootmark{b} \\
\multicolumn{6}{l}{\textit{Stellar evolution and NS retention}} \\
\mZlo & $Z=0.0002$ & metal-poor hosts & \citet{Hui1003} & $>15$ & $11^{14}_{9}$ \\
\mZhi & $Z=0.006$\tablefootmark{a} & metal-rich hosts & \citet{Ivanova0509} & $>15$ & $16.1^{16.2}_{15.2}$ \\
\mKick & Maxwellian, $\sigma=265\,\kmps$ & NS retention & \citet{Hobbs0507} & $>15$ & $12^{14}_{11}$ \\
\multicolumn{6}{l}{\textit{Pulsar physics}} \\
\mKap & $\kappa=0.025\,\msun$ & field burial & \citet{Chattopadhyay2005} & $>15$ & $12.7^{13.3}_{11.5}$ \\
\mTau & $\tau=3$\,Gyr & field decay & \citet{Ye2207} & $>15$ & $13.0^{13.7}_{11.4}$ \\
\mPo & $P_0\sim\mathcal{N}(300,150)$\,ms & birth spin & \citet{FaucherGiguere2006} & $>15$ & $12.6^{13.5}_{10.6}$ \\
\mBo & $\log(B_0/\mathrm{T})\sim\mathcal{N}(8.65,0.55)$ & birth field & \citet{FaucherGiguere2006} & $>15$ & $13^{14}_{11}$ \\
\mWind & no recycling by detached winds & wind recycling & -- & $>15$ & $12^{14}_{10}$ \\
\hline
\end{tabular}

\tablefoot{\tablefoottext{a}{Massive stars follow standard SSE, because the \citet{Tanikawa1906,Tanikawa2202} formulae are implemented only up to $Z=0.002$; an earlier version of their implementation in \mocca is described by \citet{Kamlah2204}.} \tablefoottext{b}{Only three seeds contribute to $M_{10}$; two seeds dissolve before 10\,Gyr. For two of the three surviving seeds, the measurement is 0.4--0.6\,Gyr before dissolution.}
}
\end{table*}

We perform a one-parameter-at-a-time sensitivity study around a single reference cluster, \mRef. Each of the eleven variants in Table~\ref{tab:grid_models} changes one input with respect to \mRef, and every model is evolved to 15\,Gyr, or until it dissolves, with five seeds (see below). This design isolates the response of the pulsar population to individual physical assumptions from cluster-to-cluster scatter. The aim is to measure sensitivity, not to fit individual Galactic clusters; the latter is deferred to future work (Sect.~\ref{sec:discussion}).

\paragraph{Reference cluster.} \mRef\ follows the two-population \mocca\ setup of \citet{Hypki2212,Hypki2501}, in which a more concentrated second population (SG) forms 100\,Myr after the first (FG), as suggested by the multiple populations observed in Galactic GCs \citep{Bastian1809,Milone2206}. The FG fills its tidal radius, a configuration that \citet{Hypki2501} find to reproduce best the observed SG fractions and structural parameters. The FG consists of $4\times10^{5}$ objects (single stars and binaries) with a total mass of $4.72\times10^{5}\,\msun$, a \citet{King6601} profile with $W_0=3$ and a half-mass radius of 10.4\,pc. The SG has $2\times10^{5}$ objects, $2.07\times10^{5}\,\msun$, $W_0=7$ and a half-mass radius of 1.04\,pc. Stellar masses follow a \citet{Kroupa0104} IMF between 0.08 and $150\,\msun$ in the FG and between 0.08 and $20\,\msun$ in the SG, so that single SG stars form NSs but no black holes (BHs). Both populations have $Z=0.001$ ($Z_\odot=0.02$). The cluster moves in a point-mass Galactic potential at $R_\mathrm{G}=2$\,kpc, the lower end of the range explored by \citet{Hypki2501}. The primordial binary fraction is $f_\mathrm{b}=0.95$.

\paragraph{Stellar and binary physics.} Stellar and binary evolution follow \sse/\bse \citep{Hurley0007,Hurley0202} with the updates summarised by \citet{Kamlah2204}. Stars with $m\geq20\,\msun$ use the fitting formulae of \citet{Tanikawa1906} and \citet{Tanikawa2202}, which cover $Z\leq0.002$ (interpolated between the $\log(Z/Z_\odot)=-2$ and $-1$ grids). Remnant masses follow the rapid supernova prescription of \citet{Fryer1204} and electron-capture supernovae (ECSNe) and AIC are enabled. Natal kicks of core-collapse NSs and of BHs follow \citet{Disberg2505}, scaled with the mass fallback; ECSN and AIC NSs receive $\sigma=3\,\kmps$. This distribution has more low-velocity kicks than the Maxwellian of \citet{Hobbs0507} used in \mKick. CEs use $\alpha_\mathrm{CE}=1$ and the binding energy of \citet{Claeys1403}, and mergers of an NS with a star or white dwarf retain at most $0.1\,\msun$, which can recycle the NS (Sect.~\ref{sec:mergers}). Strong encounters are integrated numerically with \fewbody \citep{Fregeau0407}.

\paragraph{Variants.} The variants (Table~\ref{tab:grid_models}) fall into three groups. The structural variants change the dynamical environment. Raising $W_0$ of the FG (\mWo) increases the central density and hence the encounter rate $\Gamma$, to which the number of MSPs in Galactic clusters is observed to scale \citep{VerbuntFreire1401,Hui1003}. Because the FG stays tidally filling, this also reduces the half-mass radii of the FG and the SG from 10.4 and 1.04\,pc to 4.6 and 0.46\,pc. Lowering the primordial binary fraction at fixed initial mass (\mFb) also changes the initial binary distributions\footnote{The number of objects rises from $6.0\times10^{5}$ to $1.06\times10^{6}$ at fixed initial mass; mass ratios drawn uniformly for all primaries and, below $5\,\msun$, separations drawn log-uniformly up to 100\,au and eccentricities drawn from a thermal distribution, without the pre-main-sequence evolution of \citet{Belloni1707}.}. Moving the cluster to $R_\mathrm{G}=8$\,kpc, the upper end of the range of \citet{Hypki2501}, at the same FG half-mass radius (\mRg) raises the initial tidal radius from 37.9\,pc to 95.4\,pc, so the FG no longer fills it ($r_\mathrm{t}/r_\mathrm{h}\approx9$). The initial density and encounter rate stay those of \mRef, so this variant separates the effect of the weaker tidal stripping and longer survival from that of the central density, which are combined in \mWo. The stellar-evolution variants change the metallicity from $Z=0.001$ of \mRef\ ($[\mathrm{Fe}/\mathrm{H}]\approx-1.3$) to $Z=0.0002$ (\mZlo, $[\mathrm{Fe}/\mathrm{H}]\approx-2.0$) and $Z=0.006$ (\mZhi, $[\mathrm{Fe}/\mathrm{H}]\approx-0.5$), a range that covers most of the Galactic cluster population \citep{Harris9610}. Observed MSP numbers correlate with metallicity in a sample of nine clusters \citep{Hui1003}, and metal-poor main-sequence donors of $0.85$--$1.25\,\msun$ lack the outer convection zone required for magnetic braking \citep{Ivanova0509}. The kick variant (\mKick) uses the Maxwellian distribution of \citet{Hobbs0507} that earlier \mocca\ models adopted; it applies to BHs as well. It changes the NS retention little (93\,\% of the NSs produced have escaped by 10\,Gyr in both models; Table~\ref{tab:escapers}), but reduces the number of recycled NSs (Sect.~\ref{sec:disc_sens}). Finally, the pulsar-physics variants change the two parameters identified as dominant by \citet{Chattopadhyay2005}, namely the burial mass-scale (\mKap) and the field-decay timescale (\mTau; $\tau=3$\,Gyr as in \citealt{Ye2207}), and the birth distributions. In the latter we replace the uniform birth-period and log-uniform birth-field distributions of \mRef\ by the Gaussian period and log-normal field distributions of \citet{FaucherGiguere2006} (\mPo\ and \mBo) at their published values. \mWind\ switches off the spin-up and field burial by wind accretion in detached binaries (Sect.~\ref{sec:spinup}).

\paragraph{Realisations and statistics.} Every model is evolved with five seeds. A seed sets both the initial model (masses, binary parameters, positions and velocities) and the random numbers used during the evolution, and the same five seeds are used for all models. For a given seed, \mRef, \mKick\ and the pulsar-physics variants therefore start from the same initial model, and their differences arise only from the changed input and from the stochastic evolution. For every scalar quantity we give the median over the seeds, which is robust to a single outlier such as an early-dissolving run, and the full range, written as $m^{\max}_{\min}$, i.e. the median $m$ with the largest and smallest value as super- and subscripts (e.g.\ $8^{12}_{5}$), with the extremes omitted in the tables when all values round to the same number. We quantify the response to each variant by the median of the variant-to-reference ratios for matching seeds.

\section{Results} \label{sec:results}

Following observational practice, an MSP is any NS with $P<30$\,ms, irrespective of its history; a low field does not identify a recycled NS (Appendix~\ref{sec:disc_floor}).
$\dot{P}$ is the magnetic-dipole value of Eq.~(\ref{eq:Pdot}) for the $P$, $B$ and mass of the NS at that output.
Unless stated otherwise, the results refer to the NSs bound to the cluster; the escaped NSs are briefly described in Sect.~\ref{sec:disc_future}.

\subsection{Cluster evolution} \label{sec:res_cluster}

We describe the cluster evolution (Fig.~\ref{fig:cluster} in Appendix~\ref{app:figs}) only as far as it matters for the NSs. The SG is added at 0.1\,Gyr; the central density and core radius are computed as in $N$-body codes \citep{Casertano8511}.

In \mRef\ the cluster loses mass through stellar evolution and tidal stripping (Table~\ref{tab:pop_t100}), and all seeds reach 15\,Gyr. The half-mass radius grows from 2.8\,pc at 0.1\,Gyr (compact SG) to 6.0\,pc at 5\,Gyr, and the binary fraction falls from 0.47 at 0.1\,Gyr to 0.18 at 10\,Gyr as wide binaries are disrupted. Most variants follow \mRef\ within the scatter, except \mWo, whose central density at 10\,Gyr is $46.7$ times that of \mRef; \mZhi, which loses less mass in winds; \mRg, which is not tidally limited; and \mFb, which expands more and dissolves at $9.4$--$10.6$\,Gyr in four of five seeds.

For the NSs, three features matter. (i) Most NSs leave at birth (Table~\ref{tab:escapers}): only 8\,\% of the NSs produced by 0.1\,Gyr and 11\,\% of those produced by 1\,Gyr are bound. About 3800 NSs form in the FG before 0.1\,Gyr and another 2700 by 0.2\,Gyr, 91\,\% of them from SG stars. (ii) The number of bound NSs is largest at 1\,Gyr ($732^{760}_{726}$ in \mRef) and declines with the cluster mass, to $475^{526}_{437}$ at 10\,Gyr, i.e.\ 7\,\% of the NSs produced, close to the $\approx8\,\%$ retained at 12\,Gyr in the \cmc\ models of \citet{Ye2019} (\mWo: $801^{834}_{748}$; \mFb: $373^{554}_{357}$ shortly before dissolution). (iii) The NSs concentrate in the core only after the BHs have left it; in direct $N$-body models, too, NS binaries form dynamically only after the BH subsystem is depleted \citep{Iwakura2611}. While a BH subsystem remains, it heats the centre and the core expands \citep{Mackey0805,Breen1307,ArcaSedda1810,Askar1808,Belczynski2018}: in \mRef\ $r_\mathrm{c}$ grows from 0.5\,pc at 1\,Gyr to 2.0\,pc at 10\,Gyr, when $40^{60}_{32}$ BHs are still bound and the core contains 7.1\,\% of the mass, 14\,\% of the bound NSs and 2 of the 40 MSPs of all seeds. The other models are similar (NSs concentrated relative to the mass by at most a factor of 2.3), except \mWo, which has lost almost all its BHs by 5\,Gyr ($9^{23}_{7}$ left); its core contracts from 0.9\,pc at 5\,Gyr to $r_\mathrm{c}\approx0.45$\,pc at 10\,Gyr and then holds 3.4\,\% of the mass but 20\,\% of its bound NSs and 34\,\% of its MSPs (45 of 132), i.e.\ concentrations by factors of 6 and 10, in line with the anticorrelation between retained BHs and MSPs in \cmc\ models \citep{Ye2019}.

\subsection{NS and MSP populations at fixed ages} \label{sec:res_tables}

\begin{table*}
\caption{Cluster, NS and MSP populations at age 10\,Gyr (\mFb: two seeds dissolve before 10\,Gyr, two dissolve 0.4--0.6\,Gyr later and one survives to 15\,Gyr). Cluster: number of objects $N$ (single stars and binaries), binary fraction $f_\mathrm{b}$, bound mass $M$ and 3D half-mass radius $r_\mathrm{h}$, from the snapshot nearest to the age. Neutron stars: bound ($N_\mathrm{NS}$), escaped ($N_\mathrm{esc}$) and produced ($N_\mathrm{prod}$) up to that age. MSPs: bound NSs with $P<30$\,ms ($N_\mathrm{MSP}$), of which radio-active ($N_\mathrm{radio}$) and with $P<10$\,ms ($N_{<10}$), and the spin frequency and period of the fastest one ($\nu_\mathrm{max}/P_\mathrm{min}$; $\nu_\mathrm{max}$ is the inverse of the median $P_\mathrm{min}$). Notation as in Sect.~\ref{sec:grid}. A dagger marks entries based on fewer seeds than the model has: in the last column, seeds without any MSP have no fastest MSP; in Table~\ref{tab:recycling}, the binary fraction of seeds without MSPs is undefined. ``--'': no seed has a value. The same quantities at 0.1, 1, 2 and 5\,Gyr are given in Appendix~\ref{app:tables}.}
\label{tab:pop_t100}
\centering
\setlength{\tabcolsep}{2pt}
\footnotesize
\begin{tabular}{lccccccccccc}
\hline\hline
 & \multicolumn{4}{c}{Cluster} & \multicolumn{3}{c}{Neutron stars} & \multicolumn{4}{c}{MSPs} \\
\cmidrule(lr){2-5} \cmidrule(lr){6-8} \cmidrule(lr){9-12}
Model & $N$ [$10^{5}$] & $f_\mathrm{b}$ & $M$ [$10^{5}$\,$\msun$] & $r_\mathrm{h}$ [pc] & $N_\mathrm{NS}$ & $N_\mathrm{esc}$ [$10^{3}$] & $N_\mathrm{prod}$ [$10^{3}$] & $N_\mathrm{MSP}$ & $N_\mathrm{radio}$ & $N_{<10}$ & $\nu_\mathrm{max}/P_\mathrm{min}$ [Hz/ms] \\
\hline
\mRef & $2.7^{3.0}_{2.2}$ & $0.18^{0.19}_{0.17}$ & $1.2^{1.4}_{1.0}$ & $5.51^{5.82}_{5.42}$ & $475^{526}_{437}$ & $6.36^{6.42}_{6.21}$ & $6.84^{6.89}_{6.73}$ & $8^{12}_{5}$ & $2^{5}_{0}$ & $1^{3}_{0}$ & $273$\,/\,$3.7^{18}_{0.83}$ \\
\mWo & $5.09^{5.17}_{5.06}$ & $0.11$ & $2.06^{2.09}_{2.05}$ & $3.78^{3.90}_{3.77}$ & $801^{834}_{748}$ & $6.41^{6.49}_{6.35}$ & $7.18^{7.33}_{7.12}$ & $27^{28}_{22}$ & $16^{18}_{6}$ & $14^{17}_{6}$ & $1016$\,/\,$0.98^{1.4}_{0.74}$ \\
\mRg & $8.49^{8.58}_{8.42}$ & $0.20^{0.20}_{0.19}$ & $3.38^{3.40}_{3.35}$ & $10.6^{11.0}_{10.2}$ & $884^{894}_{828}$ & $6.55^{6.57}_{6.44}$ & $7.39^{7.47}_{7.34}$ & $12^{18}_{7}$ & $6^{6}_{2}$ & $3^{6}_{1}$ & $1009$\,/\,$0.99^{5.0}_{0.70}$ \\
\mFb & $1.4^{2.6}_{1.2}{}^{\dagger}$ & $0.08^{0.08}_{0.07}{}^{\dagger}$ & $0.7^{1.1}_{0.5}{}^{\dagger}$ & $6.2^{6.4}_{6.1}{}^{\dagger}$ & $373^{554}_{357}{}^{\dagger}$ & $7.3^{7.4}_{7.2}{}^{\dagger}$ & $7.72^{7.77}_{7.66}{}^{\dagger}$ & $2^{2}_{1}{}^{\dagger}$ & $1^{1}_{0}{}^{\dagger}$ & $1^{1}_{0}{}^{\dagger}$ & $143$\,/\,$7.0^{28}_{0.97}{}^{\dagger}$ \\
\mZlo & $2.3^{3.0}_{1.9}$ & $0.19^{0.19}_{0.17}$ & $1.1^{1.4}_{0.9}$ & $5.6^{5.8}_{5.4}$ & $553^{592}_{482}$ & $6.92^{6.98}_{6.86}$ & $7.47^{7.52}_{7.41}$ & $9^{16}_{7}$ & $2^{5}_{0}$ & $1^{3}_{1}$ & $277$\,/\,$3.6^{6.5}_{0.72}$ \\
\mZhi & $3.63^{3.66}_{3.40}$ & $0.16^{0.17}_{0.16}$ & $1.61^{1.62}_{1.52}$ & $5.00^{5.08}_{4.92}$ & $494^{511}_{446}$ & $5.49^{5.57}_{5.46}$ & $5.97^{6.07}_{5.92}$ & $9^{13}_{8}$ & $4^{6}_{3}$ & $4^{6}_{2}$ & $1230$\,/\,$0.81^{1.9}_{0.74}$ \\
\mKick & $2.6^{3.0}_{2.3}$ & $0.18^{0.19}_{0.17}$ & $1.2^{1.4}_{1.1}$ & $5.6^{5.7}_{5.4}$ & $451^{480}_{442}$ & $6.39^{6.42}_{6.30}$ & $6.87^{6.87}_{6.76}$ & $5^{8}_{0}$ & $0^{5}_{0}$ & $1^{3}_{0}$ & $252$\,/\,$4.0^{4.1}_{0.72}{}^{\dagger}$ \\
\mKap & $2.8^{2.9}_{2.4}$ & $0.18$ & $1.27^{1.33}_{1.15}$ & $5.56^{5.63}_{5.46}$ & $494^{514}_{482}$ & $6.34^{6.38}_{6.23}$ & $6.83^{6.88}_{6.73}$ & $40^{43}_{32}$ & $36^{40}_{30}$ & $24^{26}_{17}$ & $1448$\,/\,$0.69^{1.4}_{0.68}$ \\
\mTau & $2.8^{3.0}_{2.4}$ & $0.18^{0.18}_{0.17}$ & $1.30^{1.37}_{1.14}$ & $5.57^{5.65}_{5.39}$ & $492^{548}_{466}$ & $6.29^{6.41}_{6.28}$ & $6.84^{6.90}_{6.76}$ & $2^{4}_{0}$ & $2^{4}_{0}$ & $2^{2}_{0}$ & $920$\,/\,$1.1^{12}_{0.78}{}^{\dagger}$ \\
\mPo & $2.7^{3.0}_{2.2}$ & $0.18^{0.19}_{0.17}$ & $1.26^{1.35}_{1.06}$ & $5.52^{5.65}_{5.42}$ & $475^{516}_{464}$ & $6.35^{6.41}_{6.23}$ & $6.87^{6.88}_{6.70}$ & $10^{15}_{6}$ & $3^{5}_{2}$ & $3^{5}_{1}$ & $296$\,/\,$3.4^{5.4}_{0.72}$ \\
\mBo & $2.8^{3.2}_{2.2}$ & $0.18^{0.19}_{0.17}$ & $1.3^{1.4}_{1.1}$ & $5.5^{5.7}_{5.2}$ & $493^{553}_{451}$ & $6.33^{6.39}_{6.25}$ & $6.82^{6.90}_{6.73}$ & $1^{2}_{0}$ & $1^{2}_{0}$ & $1^{2}_{0}$ & $719$\,/\,$1.4^{8.5}_{1.0}{}^{\dagger}$ \\
\mWind & $2.7^{3.0}_{2.0}$ & $0.18^{0.19}_{0.18}$ & $1.2^{1.4}_{1.0}$ & $5.6^{5.8}_{5.3}$ & $481^{542}_{437}$ & $6.35^{6.43}_{6.23}$ & $6.88^{6.88}_{6.71}$ & $3^{8}_{2}$ & $1^{4}_{0}$ & $1^{3}_{0}$ & $222$\,/\,$4.5^{26}_{0.91}$ \\
\hline
\end{tabular}

\end{table*}

Table~\ref{tab:pop_t100} lists the cluster, NS and MSP populations of every model at 10\,Gyr (other ages in Appendix~\ref{app:tables}). In \mRef\ the cluster holds $18^{22}_{9}$ MSPs at 0.1\,Gyr, $13^{20}_{8}$ at 1\,Gyr and $8^{12}_{5}$ at 10\,Gyr, of which $1^{3}_{0}$ have $P<10$\,ms. At 0.1\,Gyr most are young NSs born with $P<30$\,ms (only 4 of 18 are recycled); from 1\,Gyr on almost all are recycled (Sect.~\ref{sec:res_recycling}). The pooled radio-active fraction is 100\,\%, 99\,\% and 98\,\% at 0.1, 1 and 2\,Gyr, but 31\,\% at 5\,Gyr and 25\,\% at 10\,Gyr (median over seeds $38^{50}_{0}\,\%$), because an MSP whose field has decayed to the floor lies below the MSP death line unless it spins faster than $\approx2$\,ms (for $\alpha=0.5$\,rad and $M_\mathrm{NS}\approx1.4\,\msun$; the limit scales as $(B_\mathrm{min}\sin\alpha)^{1.04}$ and is $\approx5$\,ms for an orthogonal rotator). The shortest period per cluster is $P_\mathrm{min}=3.7^{18}_{0.83}$\,ms at 10\,Gyr (273\,Hz for the unrounded median) and 0.60\,ms (1.7\,kHz) at 1\,Gyr, faster than any known pulsar (Sect.~\ref{sec:disc_fast}).

\subsection{Recycling and MSPs} \label{sec:res_recycling}

\begin{table*}
\caption{Recycling over the lifetime and origin of the MSPs bound at 10\,Gyr. $N_\mathrm{prod}$: NSs produced; $N_\mathrm{rec}$: recycled (spun up), $f_\mathrm{rec}=N_\mathrm{rec}/N_\mathrm{prod}$, with recycled NSs assigned to the channel contributing the largest summed increase in spin frequency (merger, including CE coalescence and collisions; RLOF, including wind capture; CE survived); $N_{30}^\mathrm{birth}$: NSs with $P<30$\,ms at their first output after birth; $N_{30}^\mathrm{rec}$: recycled NSs that reach $P<30$\,ms at least once. At 10\,Gyr: bound MSPs ($P<30$\,ms), of which recycled and born fast (never spun up), and the fraction in binaries. Notation as in Table~\ref{tab:pop_t100}.}
\label{tab:recycling}
\centering
\setlength{\tabcolsep}{2.5pt}
\small
\begin{tabular}{lcccccccccccc}
\hline\hline
 & \multicolumn{8}{c}{Lifetime} & \multicolumn{4}{c}{Bound at 10\,Gyr} \\
\cmidrule(lr){2-9} \cmidrule(lr){10-13}
Model & $N_\mathrm{prod}$ [$10^3$] & $N_\mathrm{rec}$ & $f_\mathrm{rec}$ [\%] & merger & RLOF & CE & $N_{30}^\mathrm{birth}$ & $N_{30}^\mathrm{rec}$ & $N_\mathrm{MSP}$ & recycled & born fast & binary [\%] \\
\hline
\mRef & $6.84^{6.89}_{6.73}$ & $228^{260}_{208}$ & $3.3^{3.8}_{3.0}$ & $126^{142}_{113}$ & $86^{109}_{74}$ & $14^{17}_{12}$ & $1231^{1254}_{1149}$ & $170^{191}_{158}$ & $8^{12}_{5}$ & $8^{12}_{5}$ & $0$ & $40^{60}_{25}$ \\
\mWo & $7.24^{7.43}_{7.15}$ & $374^{395}_{298}$ & $5.1^{5.5}_{4.2}$ & $220^{254}_{162}$ & $107^{111}_{98}$ & $34^{43}_{28}$ & $1278^{1339}_{1241}$ & $311^{336}_{224}$ & $27^{28}_{22}$ & $26^{28}_{21}$ & $1^{3}_{0}$ & $50^{54}_{44}$ \\
\mRg & $7.40^{7.47}_{7.35}$ & $263^{288}_{227}$ & $3.6^{3.9}_{3.1}$ & $132^{148}_{117}$ & $115^{135}_{90}$ & $19^{21}_{14}$ & $1330^{1364}_{1315}$ & $179^{195}_{165}$ & $12^{18}_{7}$ & $11^{18}_{7}$ & $0^{1}_{0}$ & $54^{57}_{33}$ \\
\mFb & $7.67^{7.77}_{7.50}$ & $52^{65}_{44}$ & $0.7^{0.8}_{0.6}$ & $36^{44}_{26}$ & $14^{17}_{10}$ & $4^{7}_{2}$ & $908^{919}_{845}$ & $45^{52}_{36}$ & $2^{2}_{1}{}^{\dagger}$ & $2^{2}_{1}{}^{\dagger}$ & $0{}^{\dagger}$ & $50^{100}_{0}{}^{\dagger}$ \\
\mZlo & $7.48^{7.53}_{7.41}$ & $251^{260}_{235}$ & $3.4^{3.5}_{3.1}$ & $139^{150}_{124}$ & $100^{109}_{87}$ & $14^{16}_{11}$ & $1354^{1371}_{1326}$ & $181^{190}_{167}$ & $9^{16}_{7}$ & $9^{15}_{7}$ & $0^{1}_{0}$ & $29^{44}_{13}$ \\
\mZhi & $5.98^{6.07}_{5.92}$ & $224^{230}_{200}$ & $3.7^{3.8}_{3.4}$ & $120^{137}_{111}$ & $86^{102}_{69}$ & $11^{12}_{10}$ & $1033^{1100}_{1009}$ & $163^{178}_{153}$ & $9^{13}_{8}$ & $9^{13}_{8}$ & $0^{1}_{0}$ & $44^{54}_{25}$ \\
\mKick & $6.87^{6.88}_{6.76}$ & $176^{187}_{153}$ & $2.6^{2.7}_{2.2}$ & $68^{75}_{56}$ & $93^{103}_{78}$ & $15^{20}_{12}$ & $1230^{1288}_{1174}$ & $109^{124}_{92}$ & $5^{8}_{0}$ & $5^{8}_{0}$ & $0$ & $56^{80}_{17}{}^{\dagger}$ \\
\mKap & $6.83^{6.88}_{6.73}$ & $225^{261}_{202}$ & $3.3^{3.8}_{2.9}$ & $125^{129}_{104}$ & $89^{110}_{87}$ & $12^{22}_{11}$ & $1185^{1199}_{1139}$ & $168^{196}_{151}$ & $40^{43}_{32}$ & $39^{43}_{31}$ & $1^{1}_{0}$ & $30^{36}_{22}$ \\
\mTau & $6.84^{6.91}_{6.76}$ & $235^{239}_{200}$ & $3.4^{3.5}_{2.9}$ & $111^{126}_{103}$ & $92^{111}_{80}$ & $15^{17}_{12}$ & $1237^{1252}_{1218}$ & $162^{168}_{141}$ & $2^{4}_{0}$ & $2^{4}_{0}$ & $0$ & $50^{75}_{0}{}^{\dagger}$ \\
\mPo & $6.88^{6.89}_{6.70}$ & $237^{272}_{216}$ & $3.5^{4.0}_{3.1}$ & $117^{142}_{98}$ & $104^{114}_{91}$ & $15^{17}_{14}$ & $98^{104}_{83}$ & $168^{197}_{149}$ & $10^{15}_{6}$ & $10^{14}_{6}$ & $0^{1}_{0}$ & $40^{80}_{17}$ \\
\mBo & $6.82^{6.91}_{6.74}$ & $234^{248}_{228}$ & $3.4^{3.7}_{3.3}$ & $116^{146}_{103}$ & $103^{109}_{88}$ & $17^{25}_{14}$ & $982^{1009}_{941}$ & $141^{160}_{128}$ & $1^{2}_{0}$ & $1^{2}_{0}$ & $0$ & $0{}^{\dagger}$ \\
\mWind & $6.88^{6.88}_{6.72}$ & $193^{219}_{176}$ & $2.9^{3.2}_{2.6}$ & $117^{126}_{109}$ & $54^{85}_{50}$ & $15^{17}_{12}$ & $1182^{1272}_{1167}$ & $158^{164}_{150}$ & $3^{8}_{2}$ & $3^{8}_{2}$ & $0$ & $33^{50}_{25}$ \\
\hline
\end{tabular}

\end{table*}

We identify a spin-up when the angular velocity rises by more than 1\,\% above its minimum since birth or the last spin-up, including gradual gains over many outputs. A gain is assigned to a merger if the companion becomes a massless remnant or the NS is single (after a collision), and to a surviving CE if, between consecutive outputs, a giant companion is stripped to a He star or white dwarf while the separation decreases (\mocca\ applies the CE update in one step); the remaining gains, including detached wind capture, count as RLOF. Each NS is assigned the channel with the largest summed gain (Table~\ref{tab:recycling}).

In \mRef\ only $228^{260}_{208}$ of the $6.8\times10^{3}$ NSs produced, i.e.\ 3.3\,\%, are ever recycled. More than half of them, $126^{142}_{113}$, are recycled in mergers, $86^{109}_{74}$ in the RLOF category and $14^{17}_{12}$ in a CE that the binary survives (Appendix~\ref{sec:disc_ce}). Of the recycled NSs, $74^{77}_{70}\,\%$ reach $P<30$\,ms at least once.

Many more NSs are born as MSPs: $1231^{1254}_{1149}$, or 18\,\%, have $P<30$\,ms at their first output (22\,\% are expected for $P_0$ uniform in 10--100\,ms; the fastest spin down before that output). They do not stay MSPs: most escape at birth, and with the median birth field of $3\times10^7$\,T an NS born with $P_0=20$\,ms exceeds 30\,ms after $\sim0.4$\,Myr; only NSs born with $B_0\lesssim10^{6}$\,T keep $P<30$\,ms for 10\,Gyr. Hence the MSPs bound at 10\,Gyr are almost exclusively recycled ($8^{12}_{5}$ of $8^{12}_{5}$ in \mRef; in all models at most three MSPs per cluster are born with $P_0<30$\,ms and never recycled). In \mPo, with $P_0\sim\mathcal{N}(300,150)$\,ms, only 98 NSs are born as MSPs, yet it has $10^{15}_{6}$ MSPs at 10\,Gyr, close to \mRef. In \mRef\ $40^{60}_{25}\,\%$ of the MSPs at 10\,Gyr are in binaries; 13 of the 15 binary MSPs of the five seeds have a He or CO white dwarf companion, one an NS and one a low-mass main-sequence star. Main-sequence companions are most common in \mWo\ (11 of 65).

\subsection{$P$--$\dot{P}$ diagram and evolutionary tracks} \label{sec:res_ppdot}

\begin{figure*}
\centering
\includegraphics[width=\textwidth]{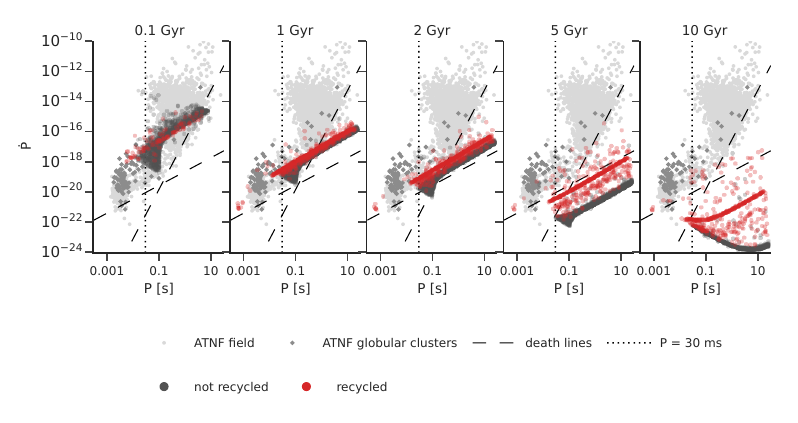}
\caption{$P$--$\dot{P}$ diagram of the bound NSs of \mRef\ (five seeds combined) at the five ages. Red: recycled by that age; dark grey: not recycled. Background (all $P$--$\dot{P}$ diagrams, for orientation only): observed $\dot{P}>0$ of ATNF pulsars \citep[v2.9.0;][]{Manchester0504} in the field (light grey) and in GCs (grey diamonds; including the cluster acceleration, Sect.~\ref{sec:disc_obs}); dashed: death lines of \citet{Rudak1994}; dotted: $P=30$\,ms.}
\label{fig:ppdot_ref}
\end{figure*}

Figure~\ref{fig:ppdot_ref} shows the bound NSs of \mRef\ in the $P$--$\dot{P}$ diagram (all models at 10\,Gyr in Fig.~\ref{fig:ppdot_models}). At 0.1\,Gyr the population resembles the observed canonical pulsars, shifted to lower $\dot{P}$ by the inclination (Sect.~\ref{sec:disc_alpha}). Field decay then moves the non-recycled NSs down at nearly constant $P$; by 10\,Gyr 33\,\% of the bound NSs have reached the floor $B_\mathrm{min}$ and form a sequence $\dot{P}\propto P^{-1}$ at $\dot{P}\sim10^{-23}$. A few recycled NSs lie in the observed MSP region ($P\lesssim10$\,ms, $\dot{P}\sim10^{-21}$--$10^{-20}$), but most are merger products spun up to $\approx2$\,ms that kept $\sim2\times10^{7}$\,T and spun down to $P\gtrsim0.1$\,s within a few tens of Myr; their fields decay slowly after accretion (Eq.~\ref{eq:tau_adaptive}), so they lie above the non-recycled NSs. In \mKap\ they are buried to $\sim4\times10^{5}$\,T and stay at shorter periods (Sect.~\ref{sec:res_spin}).

\begin{figure}[!htb]
\centering
\includegraphics[width=\columnwidth]{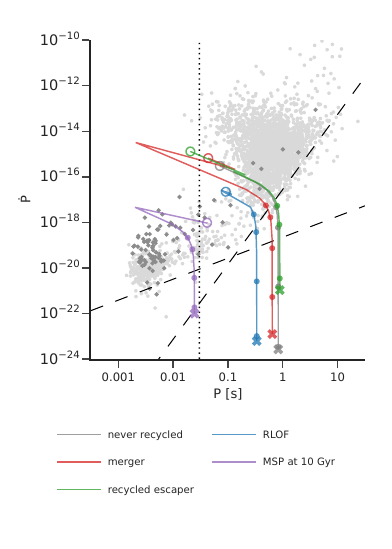}
\caption{Tracks in the $P$--$\dot{P}$ diagram of the typical NS of each class in \mRef: never recycled and bound at 10\,Gyr; recycled by RLOF; recycled in a merger (the track joins the NS and the merger product, which continues under the companion's identifier); MSP at 10\,Gyr; recycled NS that escapes after its birth. Circles: first output; crosses: last output; dots: 1, 2, 5 and 10\,Gyr. $\dot{P}$ is the dipole value of Eq.~(\ref{eq:Pdot}); during mass transfer the accretion torque (Eq.~\ref{eq:Omegadot_acc}) dominates and the actual $\dot{P}$ differs. Background as in Fig.~\ref{fig:ppdot_ref}.}
\label{fig:tracks}
\end{figure}

Figure~\ref{fig:tracks} follows the typical NS of each class in \mRef, i.e.\ the one closest to the class medians. The never-recycled NS is born with $P=71$\,ms and $B=3\times10^{7}$\,T, spins down to 0.8\,s and drops to the field floor. The RLOF-recycled NS accretes $0.04\,\msun$ from a He white dwarf over 6\,Gyr and is spun up only to 0.07\,s. The merger product jumps from 133\,ms to 2.1\,ms at the merger (0.13\,Gyr) and is back at $P=0.6$\,s and $B=7\times10^{6}$\,T at 2\,Gyr. The typical MSP at 10\,Gyr, also a merger product, keeps $P=24$\,ms because its field reached the floor before it could spin down further, and the typical recycled escaper, recycled by RLOF, leaves after 6\,Gyr with $P=0.9$\,s.

\subsection{Spin and field evolution} \label{sec:res_spin}

\begin{figure}[!htb]
\centering
\includegraphics[width=\columnwidth]{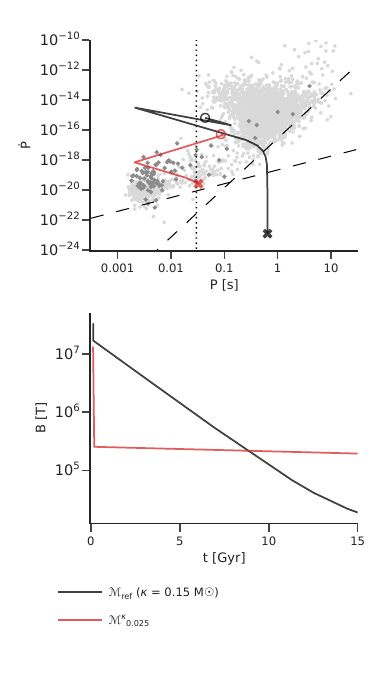}
\caption{Typical merger-recycled NS in \mRef\ ($\kappa=0.15\,\msun$, black) and in \mKap\ ($\kappa=0.025\,\msun$, red): $P$--$\dot P$ track (top; background as in Fig.~\ref{fig:ppdot_ref}) and $B(t)$ (bottom). Circles: first output; crosses: last output.}
\label{fig:tracks_kappa}
\end{figure}

Figure~\ref{fig:boxes} shows the distributions of $P$ and $B$ of the bound NSs. In \mRef\ the median period grows from 0.19\,s at 0.1\,Gyr to 0.70\,s at 1\,Gyr and stays at $\approx0.8$\,s, while the median field decays from $2.7\times10^{7}$\,T to $1.4\times10^{4}$\,T at 10\,Gyr; the periods freeze because the spin-down rate scales with $B^2$. The recycled NSs, mostly merger products, have shorter periods (median 0.60\,s at 10\,Gyr) and higher fields, which decay more slowly after accretion. The models differ mainly in the field: \mBo\ starts about ten times higher (median $\approx4\times10^{8}$\,T) and its NSs spin down to several seconds, and \mTau\ keeps fields of $\sim10^{6}$\,T at 10\,Gyr.

\mKap\ buries the fields of recycled NSs more strongly ($\sim$8--10$\times$ lower up to $\sim$2\,Gyr than in \mRef), but the stronger burial also lengthens the decay timescale (Eq.~\ref{eq:tau_adaptive}), so by 10\,Gyr their fields are higher ($\sim3\times10^{5}$\,T) than in \mRef\ ($\sim10^{5}$\,T). Figure~\ref{fig:tracks_kappa} shows this for a typical merger product: in \mRef\ it keeps most of its field, spins down to $\sim1$\,s and has $P=0.64$\,s and $B=1.2\times10^{5}$\,T at 10\,Gyr; in \mKap\ it is buried to $2.5\times10^{5}$\,T, hardly decays and has $P=28$\,ms and $B=2.1\times10^{5}$\,T at 10\,Gyr.

The fastest spins come from RLOF, not from mergers, whose products reach $P\approx2$--3\,ms, set by the angular momentum of the accreted $0.1\,\msun$. NSs recycled by RLOF reach sub-ms periods when they accrete more than $\sim0.5\,\msun$, mostly in long, conservative mass transfer from an intermediate-mass donor, with the first spin-up at 0.2--0.8\,Gyr (10th--90th percentile), and grow to 1.8--3.0\,$\msun$, up to the maximum NS mass of \bse\ in our runs ($m_\mathrm{NS,max}=3\,\msun$). In all models together, 229 recycled NSs reach $P<1.396$\,ms, the period of the fastest known pulsar \citep{Hessels0603}, with a median final mass of $2.9\,\msun$; both exceed what is observed (Sect.~\ref{sec:disc_fast}).

\subsection{Evolutionary routes} \label{sec:res_routes}

Of 6840 NSs produced in \mRef\, 5978 escape at birth, i.e.\ within 0.1\,Gyr of their formation (Table~\ref{tab:escapers}). These include $57^{76}_{52}$ recycled NSs, mostly merger products, which were recycled shortly after their formation (median 0.1\,Myr) and still left the cluster at birth, $26^{27}_{22}$ of them with $P<30$\,ms; the fates of the retained NSs are given in Appendix~\ref{app:routes}.

The 40 MSPs bound at 10\,Gyr in the five seeds of \mRef\ follow four routes (Appendix~\ref{app:routes}): long RLOF from an intermediate-mass donor (6 MSPs), which produces the fastest pulsars of the model (Sect.~\ref{sec:disc_fast}); RLOF from an evolved donor (9 MSPs); a merger with a Hertzsprung-gap or core-He-burning star shortly after the formation of the NS (24 MSPs), which leaves the NS only partially recycled and mostly radio-dead; and a CE that the binary survives (1 MSP).
No MSP of \mRef\ at 10\,Gyr was born with $P_0<30$\,ms without being recycled later. Table~\ref{tab:recycling} shows that the same routes operate in all models; only their weights change (Sect.~\ref{sec:disc_sens}).

In \mRef\ 13 of the 15 RLOF-recycled MSPs accrete from the primordial companion of the NS progenitor (Appendix~\ref{app:routes}).

\section{Discussion} \label{sec:discussion}

\subsection{Response to the cluster and pulsar inputs} \label{sec:disc_sens}

Figure~\ref{fig:sensitivity} compares each variant with \mRef\ for the same seed. \mRef, \mKick\ and the pulsar-physics variants share the initial model of each seed, so the spread of their cluster-level quantities (grey bands) measures the stochastic noise of the dynamical evolution: $\pm20\,\%$ in the number of bound NSs at 10\,Gyr and up to 20\,\% in the bound mass. The inputs fall into two groups.

The environment sets how many NSs are recycled; only the structural variants and the kick distribution change this number beyond the noise (Table~\ref{tab:recycling}). In \mWo\ $374^{395}_{298}$ NSs are recycled ($\times1.6$), mostly because mergers rise from $126$ to $220$, $62^{68}_{30}$ of them collisions in dynamical encounters, which are almost absent in \mRef. Many collisions happen late: \mWo\ has lost almost all its BHs by 5\,Gyr, after which its NSs sink into the core (Sect.~\ref{sec:res_cluster}), where encounters are most frequent \citep{VerbuntFreire1401}, as in the \cmc\ models of \citet{Ye2019}. In \mWo, 38 of its 132 MSPs at 10\,Gyr (five seeds combined) were recycled in such a collision, 32 of them after 5\,Gyr; most are single, like the MSPs from late NS--star tidal disruptions in \cmc\ models \citep{Kremer2207,Ye2401}, and, like other mergers, they retain at most $0.1\,\msun$ (Sect.~\ref{sec:mergers}). \mFb\ recycles only $52^{65}_{44}$ NSs ($\times0.2$) although it produces more NSs, consistent with a substantial primordial contribution, although its initial binary distributions also differ (Sect.~\ref{sec:grid}). With the \citet{Hobbs0507} kicks (\mKick), mergers drop from $126$ to $68$ while RLOF recycling is not reduced ($93$ vs.\ $86$): the stronger kicks unbind or eject the binaries that would merge. Metallicity changes the number of NSs produced ($-12\,\%$ at $Z=0.006$, $+10\,\%$ at $Z=0.0002$) but not the recycled fraction.

The pulsar physics leaves the bound NSs within the noise ($\pm20\,\%$) but sets how many of them remain MSPs: the number of MSPs at 10\,Gyr changes by median paired factors between 0.08 (\mBo) and 4.6 (\mKap). In \mWind\ detached wind capture still adds mass but no spin-up or burial; $54$ instead of $86$ NSs then count as RLOF-recycled, and \mWind\ retains $3^{8}_{2}$ MSPs at 10\,Gyr (median paired ratio 0.6). In \mKap\ merger products end with $B\sim4\times10^{5}$\,T instead of $\sim2\times10^{7}$\,T (Sect.~\ref{sec:res_ppdot}) and 25 rather than 4 of them per cluster remain MSPs; the cluster holds $40^{43}_{32}$ MSPs, $36^{40}_{30}$ of them radio-active. In \mTau\ the merger products do not reach the field floor within 10\,Gyr and keep spinning down, leaving $2^{4}_{0}$ MSPs. In \mBo\ the ten times higher birth fields limit the RLOF spin-up (median shortest period 0.9\,s, versus 82\,ms in \mRef), and only one MSP remains. The birth-spin distribution hardly matters: \mPo\ has 13 times fewer NSs born as MSPs, but these do not survive in \mRef\ either.

Among the environmental variants the MSP number follows the recycling and the retention of NSs: \mWo\ has $27^{28}_{22}$ MSPs at 10\,Gyr ($\times2.8$, of which 16 radio-active) and \mFb\ one or two. \mRg\ recycles somewhat more NSs ($263^{288}_{227}$) but keeps almost twice as many bound at 10\,Gyr ($0.88\times10^{3}$ vs.\ $0.47\times10^{3}$) and has $12^{18}_{7}$ MSPs ($\times1.5$), so its excess comes from the weaker tidal stripping, not from a higher encounter rate; in \mWo\ both act. \mKick\ ($5^{8}_{0}$) and the metallicity variants ($9^{16}_{7}$ and $9^{13}_{8}$, median paired ratios 1.25 and 1.12) are consistent with \mRef\ within the scatter between seeds, so neither the observed correlation of MSP numbers with metallicity \citep{Hui1003}, which \citet{Bagchi1111} did not confirm, nor its absence can be established with five realisations.

\subsection{Sub-millisecond spins and very massive NSs} \label{sec:disc_fast}

The fastest MSPs of our models spin faster than any known NS. In \mRef, $13\,\%$ of the MSPs bound at 1\,Gyr (95\,\% binomial interval 6--23\,\%, seeds combined) and $10\,\%$ (3--24\,\%) of those bound at 10\,Gyr have $P<1.396$\,ms, all of them below 1\,ms, and such pulsars are present in 3 of 5 seeds at 1\,Gyr. They accreted 1.1--1.7\,$\msun$ in long, stable, fully conservative RLOF, i.e.\ the intermediate-mass X-ray binary channel of \citet{Davies9811} with all the transferred mass retained, and have 2.2--3.0\,$\msun$; 15 RLOF-recycled NSs in the five seeds of \mRef\ exceed $2.35\,\msun$.

Observationally, the fastest known pulsar spins at 716\,Hz \citep{Hessels0603}, none of the more than 700 known MSPs spins faster than 1\,ms \citep{Tauris2608}, and the spin distribution of accreting NSs is cut off near 730\,Hz \citep{Chakrabarty0307,Patruno1711}. The most massive NSs with precise masses have 2.0--2.35\,$\msun$ \citep{Antoniadis1304,Fonseca2104,Romani2207}; heavier objects remain candidates or may be light BHs \citep{Freire0711,Barr2401,Abbott2006}. The maximum mass of non-rotating NSs is $\lesssim2.16^{+0.17}_{-0.15}\,\msun$, and uniform rotation supports only about $20\,\%$ more \citep{Rezzolla1711}, so our most massive recycled NSs should have collapsed to BHs \citep{Belczynski0806}. With a maximum NS mass of 2.2--2.5\,$\msun$ the RLOF route would produce lower-mass-gap BHs with white dwarf companions instead, as found in dense clusters (e.g.\ the companion of NGC~1851E; \citealt{Barr2401}; see also \citealt{Ye2411}). With our fixed $R_\mathrm{NS}=9.74$\,km, a 2.8--3.0\,$\msun$ NS would also violate the causality limit on the compactness ($GM/Rc^2=0.43$--0.46 vs.\ $\approx0.35$; \citealt{Lattimer1603}), outside the validity of the moment-of-inertia fit \citep{Lattimer2005}.

Could such pulsars remain undetected in clusters? Radio searches are biased against sub-ms pulsars by dispersion and scattering and, for binaries, by acceleration searches (three of the four sub-ms MSPs of \mRef\ at 10\,Gyr have He white dwarf companions), but dedicated searches have found none, \citet{Tauris2608} conclude that selection effects are not the main reason, and \citet{Liu2312} found the bias from pulse broadening negligible for the known MSPs. A model cluster holds about eight MSPs at 10\,Gyr and lacks a sub-1.4\,ms pulsar with a probability of $(1-0.10)^{8}\approx0.43$, or 0.8 at the lower end of the interval, so no single cluster contradicts the model. For the census of about 300 cluster MSPs (Sect.~\ref{sec:intro}), however, even the lower end predicts more than 8 pulsars faster than 1.396\,ms without selection effects, while none is observed, a tension that selection effects alone are unlikely to remove.

The physics points the same way. \citet{Tauris2608} argue that sub-ms pulsars are rare because recycling is inefficient, mass transfer in the most favourable binaries is short, and a sub-ms pulsar with $B\sim10^4$\,T spins down to $P>1$\,ms within a few hundred Myr. All three conditions are relaxed in our models: stable RLOF is conservative below the Eddington rate, whereas observed binary MSPs suggest that less than half of the transferred mass is retained \citep{Antoniadis1206,Tauris1208}; mass transfer from intermediate-mass donors lasts $\sim0.3$\,Gyr; and the dipole spin-down at fixed field is lower by a factor of about 17 for a $2.8\,\msun$ NS than for an orthogonal rotator with $R_\mathrm{NS}=10$\,km and $1.4\,\msun$ (factor 0.20 from $\alpha$ and $R_\mathrm{NS}$, and a 3.4 times larger moment of inertia), so our sub-ms pulsars keep $P<1$\,ms for Gyr.

\subsection{Comparison with observed cluster pulsars} \label{sec:disc_obs}

A quantitative comparison with the observed GC pulsars requires models of individual clusters and of the radio selection (Sect.~\ref{sec:disc_limits}); here we compare only the binary fraction, the companions and the spin periods of the MSPs; a comparison of $\dot{P}$ would require intrinsic values, corrected for the acceleration in the cluster potential \citep{Phinney9101,Freire1706}. The ATNF catalogue (v2.9.0; \citealt{Manchester0504}) lists 253 GC MSPs with timing solutions, 53\,\% of them in binaries. For 120 of the 135 binaries the companion is classified: 61 have a He white dwarf, 37 an ultralight companion (black widows), 14 a main-sequence companion (mostly redbacks), 5 a CO white dwarf and 3 an NS.

In \mRef\ a similar fraction of the MSPs is in binaries at 10\,Gyr ($40^{60}_{25}\,\%$), but the isolated MSPs are mostly partially recycled merger products with $P=4$--29\,ms, most of them below the death line, whereas the observed isolated MSPs have a median period of 5.1\,ms; of the radio-active MSPs of \mRef, 70\,\% are in binaries. Fast isolated MSPs appear in the dense \mWo, where 41\,\% of the radio-active MSPs are isolated, with a median period of 3.6\,ms, in line with the observation that clusters with a high encounter rate per binary host more isolated pulsars and products of exchange encounters \citep{VerbuntFreire1401,Ye2401,deMenezes2611}.

The companions differ more. Over all models, the radio-active binary MSPs at 10\,Gyr have He (39\,\%) or CO (53\,\%) white dwarf companions; 13 have a main-sequence companion. Spider pulsars, 42\,\% of the classified observed companions (e.g.\ five of the eight binary pulsars in $\omega$~Cen are black widows; \citealt{ColomiBernadich2611}) and possibly enhanced in GCs by exchange encounters \citep{King0310}, are rare in our models, because \bse\ does not follow the ablation and irradiation that shape them \citep{Chen1309}. CO white dwarfs are over-represented: in \mRef\ five of the 7 CO white dwarf companions are remnants of the evolved donors of the RLOF route, and the other two belong to the CE and merger routes. \citet{Ivanova0805} found that accretion in a CE and from white dwarf donors yields MSPs unlike the observed ones; in \mRef\ only one MSP comes from a CE, and the evolved-donor RLOF MSPs accrete from evolved stars, not white dwarfs.

\subsection{Uncertainties of the pulsar model} \label{sec:disc_limits}

\paragraph{Inclination angle and field normalisation.} \label{sec:disc_alpha} At fixed $B$, $\alpha = 0.5$\,rad gives a spin-down rate $\sin^{-2}(0.5)\approx4.35$ times lower than $\alpha=\pi/2$. A change of $\alpha$ can be absorbed into a rescaling $B\to B/\sin\alpha$ when the field distribution is fitted \citep{Oslowski2011}, but not entirely in our models: the equilibrium period depends on $B$ alone, the field floor $B_\mathrm{min}$ is fixed, and the birth fields are prescribed. Observed fields are usually inferred for $\alpha=\pi/2$, $R_\mathrm{NS}=10$\,km and $I=10^{38}$\,kg\,m$^2$, so at the same $\dot{P}$ our field is 2.3 times (0.36\,dex) larger; the comparison with other implementations and the consequence for the birth fields of \mBo\ are given in Appendix~\ref{app:alpha}.

\paragraph{Other limitations.} We do not model the propeller phase, which may inhibit accretion when $R_M$ exceeds the corotation radius (included in \sevn; \citealt{Sgalletta2312}), the alignment of the magnetic and spin axes with age \citep{Young2010}, alternative CE spin-up prescriptions (Sect.~\ref{sec:CE}), or interactions between inputs, such as the high birth fields of \mBo\ combined with the strong burial of \mKap. The outcome of an NS merging with a giant, our main merger route, is uncertain: it may form a Thorne--\.{Z}ytkow object \citep{Thorne7703,Podsiadlowski9505}, or the NS may accrete efficiently and collapse to a BH \citep{Everson2408,HutchinsonSmith2412}, so the merger cap of $0.1\,\msun$ (Sect.~\ref{sec:mergers}) is a simplification. The radio selection is limited to the death lines and the efficiency criterion; the beaming fraction \citep{Kramer9807} and the luminosity function and flux limits of cluster surveys \citep{Bagchi1111,Chennamangalam1305} are not modelled.

\subsection{Future work} \label{sec:disc_future}

Future applications include a systematic survey of the Galactic GC system \citep[cf.][]{Lawson2703}, with targets such as Terzan~5, M15 and NGC~6517 that host large MSP populations \citep{Manchester0504,Padmanabh2403}, an M71 analogue for the comparison with \citet{Song2511}, a 47~Tuc analogue, whose pulsar accelerations constrain the central mass distribution and a possible intermediate-mass BH \citep{Freire1706,Kiziltan1702,Abbate1811}, and a census of the MSP formation channels \citep{Ivanova1302}.

Most NSs leave the cluster: in \mRef\ 88\,\% of the NSs produced escape within 0.1\,Gyr of their formation (median 1.5\,Myr after birth), consistent with ejection by natal kicks, and a further 6\,\% leave later (Table~\ref{tab:escapers}), among them $76^{101}_{61}$ recycled NSs per cluster, only $4^{9}_{3}$ of them with $P<30$\,ms. Following them in the Galactic potential will quantify the contribution of GCs to the field MSPs \citep{King0310} and, for clusters that spiralled into the Galactic Centre, to its MSP population and the GeV excess \citep{Brandt1510,Abbate1801,Fragione1804,ArcaSedda1809}.

A few GCs host apparently young pulsars \citep{Boyles1111}, six of them slow ($P=0.3$--4\,s), which \citet{Kremer2409} and \citet{Kremer2305} attributed to the late collapse of white dwarfs. In \mRef\ $23^{31}_{14}$ NSs per cluster form between 1 and 10\,Gyr, 90\,\% of them through AIC; with the usual birth spins and fields and dipole spin-down at constant field, they give on average $0.19$ pulsars with $\tau_\mathrm{c}=P/2\dot{P}<0.1$\,Gyr per cluster, $0.09$ of them with $P=0.3$--4\,s and $B>10^{7}$\,T, i.e.\ a few in the 46 clusters with known pulsars, of the order of the observed number. NSs formed in white dwarf mergers may instead be born with different spins and fields, possibly as magnetars \citep{Kremer2108,Kremer2305,Kirsten2202}, and deserve a dedicated study.

The models can also address redbacks, black widows, DNSs and pulsar--BH binaries (Chattopadhyay et al. in prep.; \citealt{Song2509,Chattopadhyay2510b}), and the metallicity dependence of MSP yields \citep{Ivanova0509,Hui1003}, and provide predictions for the MeerKAT TRAPUM and FAST surveys \citep{Ridolfi2106,Das2502}.

\section{Conclusions} \label{sec:conclusions}

We have implemented the NS spin and magnetic-field evolution of \citet{Chattopadhyay2005} in \mocca\ and studied twelve two-population cluster models with five realisations each. We find the following.

\begin{enumerate}
\item Recycling is rare and mostly partial: only 3.3\,\% of the NSs produced in \mRef\ are recycled, more than half of them in mergers that leave a high field, yet all 40 MSPs of \mRef\ at 10\,Gyr are recycled (Sects.~\ref{sec:res_recycling} and \ref{sec:res_ppdot}).
\item The environment sets how many NSs are recycled: the denser \mWo\ recycles 1.6 times as many NSs and has 2.8 times as many MSPs at 10\,Gyr, many of them recycled in late collisions after its BHs are lost; \mRg\ retains 1.5 times as many MSPs, the low-binarity \mFb\ recycles a fifth as many NSs, and no effect of metallicity can be established (Sect.~\ref{sec:disc_sens}).
\item The pulsar physics sets how many recycled NSs remain MSPs: the burial mass scale, the birth fields and the decay timescale change their number at 10\,Gyr by factors of 2.5--12. Fewer than half of the MSPs of \mRef\ are radio-active, because at the field floor they lie below the death line unless they spin faster than $\approx2$\,ms (Sect.~\ref{sec:disc_sens} and Appendix~\ref{sec:disc_deathline}).
\item Long, fully conservative RLOF from intermediate-mass donors produces sub-millisecond pulsars of 2--3\,$\msun$, 10\,\% of the MSPs of \mRef\ at 10\,Gyr, which selection effects are unlikely to hide; the accretion efficiency and the maximum NS mass must be constrained before they can be compared with observations (Sect.~\ref{sec:disc_fast}).
\item The model MSPs have a binary fraction similar to the observed one, but their isolated MSPs are mostly radio-dead merger products, spiders are rare and CO white dwarf companions are over-represented; late AIC may explain the young, slow pulsars in GCs (Sect.~\ref{sec:disc_future}).
\end{enumerate}

The predicted MSP populations thus depend as much on the poorly constrained burial and birth-field parameters as on the cluster environment; constraining these parameters and modelling individual clusters with their radio selection are the next steps (Sect.~\ref{sec:disc_future}).

%%%%%%%%%%%%%%%%%%%%%%%%%%%%%%%%%%%%%%%%%%%%%%%%%%%%%%%%%%%%%%%%%%%%%%%%%%%

\begin{acknowledgements} 
The research was supported by the Polish National Science Center (NCN) through the grant 2021/41/B/ST9/01191. AA acknowledges that this research was funded in part by the Polish National Science Center (NCN) grant number 2024/55/D/ST9/02585. For the purpose of Open Access, the author has applied a CC BY public copyright licence to any Author Accepted Manuscript (AAM) version arising from this submission.
\end{acknowledgements} 

\section*{Data availability}

Data available on request.

%%%%%%%%%%%%%%%%%%%%%%%%%%%%%%%%%%%%%%%%%%%%%%%%%%%%%%%%%%%%%%%%%%%%%%%%%%%

\bibliographystyle{aa} \bibliography{ms}

%%%%%%%%%%%%%%%%%%%%%%%%%%%%%%%%%%%%%%%%%%%%%%%%%%%%%%%%%%%%%%%%%%%%%%%%%%%

\begin{appendix}
\onecolumn

\section{Additional results} \label{app:results}

\subsection{Evolutionary routes of the MSPs of \texorpdfstring{\mRef}{the reference model}} \label{app:routes}

Of the 847 retained, 677 are never recycled (medians over the five seeds of \mRef, so the sub-counts need not add up to the totals); by 10\,Gyr 273 of these have escaped later, 391 are still bound and slow, and 11 were absorbed by a companion in a merger (the NS's mass lives on in the merger product). Of the 92 merger-recycled and 67 RLOF-recycled NSs, 4 and 3, respectively, are bound MSPs at 10\,Gyr. Across the grid, only three NSs became BHs at 11.2--13.4\,Gyr, all in \mWo\ (two in one realisation and one in another).

The 40 MSPs bound at 10\,Gyr in the five seeds of \mRef\ (Sect.~\ref{sec:res_routes}) follow four routes.

\begin{itemize}
\item Long RLOF from an intermediate-mass donor (6 MSPs). Mass transfer starts while the donor is on the main sequence and continues through the Hertzsprung gap and onto the red giant branch; it lasts $\sim0.3$\,Gyr, and the main spin-up happens at 0.4--1.2\,Gyr. The transfer is stable, sub-Eddington and fully conservative. The NS accretes 1.1--1.7\,$\msun$ and becomes a 2.2--3.0\,$\msun$ NS with $P=0.8$--27.5\,ms and $B\approx(1$--$41)\times10^4$\,T at 10\,Gyr; all six are radio-active, and three keep a He white dwarf companion while the other three are single. These are the fastest pulsars of the model (Sect.~\ref{sec:disc_fast}).
\item RLOF from an evolved donor (9 MSPs). The donor is a Hertzsprung-gap, giant or naked He star when mass transfer starts; the main spin-up happens at 0.1--9.4\,Gyr, the NS gains 0.01--0.28\,$\msun$ in total and reaches $P=3.7$--29.0\,ms. Five of the nine have CO white dwarf companions, the others a He white dwarf, an NS, a low-mass main-sequence star, or none.
\item Merger with a Hertzsprung-gap or core-He-burning star (24 MSPs). The merger happens at 0.03--0.15\,Gyr, the NS retains $0.1\,\msun$, is spun up to $\approx2$\,ms and spins down to $P=4$--29\,ms while its field decays to $(1.3$--$5.2)\times10^4$\,T. These MSPs are only partially recycled, 21 of them are single, and 23 of them lie below the MSP death line at 10\,Gyr, as do six of the nine MSPs of the previous route.
\item CE with a Hertzsprung-gap donor (1 MSP). The binary survives the CE at 0.18\,Gyr, the NS is spun up to 4.3\,ms (Appendix~\ref{sec:disc_ce}) and keeps a CO white dwarf companion; at 10\,Gyr it has $P=24$\,ms and is radio-dead.
\end{itemize}

In \mRef\ 13 of the 15 RLOF-recycled MSPs accrete from the primordial companion of the NS progenitor: the donor at the start of the accretion and the progenitor form a binary in the initial model, so none of these 13 binaries was assembled by an exchange or a capture. This agrees with the low central density of \mRef, in which 73\,\% of the NS binaries bound at 10\,Gyr are primordial pairs. In the denser \mWo, 24 of its 38 RLOF-recycled MSPs at 10\,Gyr (five seeds combined) accrete from a primordial companion, and 49\,\% of the NS binaries are primordial pairs.

\subsection{Death line} \label{sec:disc_deathline}

The number of radio-active MSPs depends little on the choice of death line. At 10\,Gyr \mRef\ has $2^{5}_{0}$ radio-active MSPs with the fiducial criterion (Sect.~\ref{sec:deathline}), $2^{5}_{0}$ without the efficiency criterion, $2^{5}_{0}$ if they must also lie above the canonical line, and $2^{6}_{0}$ with the line of \citet{Bhattacharya9202}, $B/P^2=1.7\times10^{7}$\,T\,s$^{-2}$ for the conventional field, used in the \cmc\ models \citep{Ye2019}. Over all runs, 56\,\% of the MSPs bound at 10\,Gyr are radio-active with the fiducial criterion, 56--66\,\% with the other lines and 73\,\% with the efficiency criterion alone. The radio-dead MSPs lie a median of 0.2\,dex in $\dot{P}$ below the most permissive of these lines (87 of 282 lie above it but fail the efficiency criterion or the MSP line), so a death valley of finite width \citep{ChenRuderman1993} would give similar numbers. The inverse-Compton line of \citet{Zhang0001} for a dipole field, derived for normal pulsars, would leave no model MSP radio-active and lies above 436 of the 438 MSPs with $\dot{P}>0$ in the ATNF catalogue, so we do not use it.

\subsection{NSs that survive a common envelope} \label{sec:disc_ce}

Counting all NSs that survive a CE with the same companion (identified as in Sect.~\ref{sec:res_recycling}), whatever their dominant spin-up channel, \mRef\ has $17^{20}_{13}$ per cluster, mostly with a red-giant or thermally pulsing AGB companion and at a median age of 0.19\,Gyr (\mWo: $56^{61}_{39}$; \mFb\ 4; all 60 runs together 1158). For the first such event per NS before 10\,Gyr in \mRef, the median period falls from $92$ to $5.0$\,ms; the pre-CE field has a median of $2.0\times10^{7}$\,T and keeps a median 77\,\% of its value, so these NSs spin down rapidly. The CE channel therefore adds recycled NSs (Table~\ref{tab:recycling}) but hardly any MSPs at 10\,Gyr: one of the 40 MSPs of \mRef\ (Sect.~\ref{sec:res_routes}).

\subsection{Field floor and the definition of MSPs} \label{sec:disc_floor}

With $\tau=1$\,Gyr and $B_\mathrm{min}=10^4$\,T, every NS that is never recycled decays to $(1$--$13)\times10^4$\,T by 9\,Gyr (e.g.\ $B_0=10^{8}$\,T gives $2.2\times10^{4}$\,T), i.e.\ into the field range of MSPs, so a low field does not identify a recycled pulsar. We therefore define MSPs by their period alone, as observers do, and report separately whether they were recycled (Sect.~\ref{sec:res_recycling}). Applying the bottom field of accreting NSs \citep{ZhangKojima2006} also as the floor of the isolated decay follows \citet{Chattopadhyay2005}.

\subsection{Inclination angle and field normalisation} \label{app:alpha}

Of the factor 2.3 between our fields and those inferred for an orthogonal rotator at the same $\dot{P}$ (Sect.~\ref{sec:disc_alpha}), a factor 2.1 is due to $\alpha$. Including the NS radius and moment of inertia, the spin-down rate at fixed $B$ for a $1.4\,\msun$ NS is 0.20 (ours) and 0.56 (\citealt{Chattopadhyay2510b}; $30^\circ$, 12\,km) of that of \citet[][$\pi/2$, 10\,km]{Song2509,Song2511}. For the same reason, the log-normal birth fields of \citet{FaucherGiguere2006}, derived for an orthogonal rotator, are not fully consistent with our $\alpha$: matching their calibration would require shifting the mean by $\log_{10}(1/\sin0.5)\approx0.32$\,dex, from $\log_{10}(B_0/\mathrm{T})=8.65$ to 8.97, whereas \mBo\ uses the published mean.

\clearpage

%%%%%%%%%%%%%%%%%%%%%%%%%%%%%%%%%%%%%%%%%%%%%%%%%%%%%%%%%%%%%%%%%%%%%%%%%%%

\begin{table}[!htbp]
\section{Additional tables} \label{app:tables}
\centering   
\caption{Fiducial parameters of the pulsar evolution model implemented in \mocca (reference model \mRef). The parameters varied in the model grid are listed in Table~\ref{tab:grid_models}.}  
\label{tab:pulsar_params} 
\small
\setlength{\tabcolsep}{4pt}
\newcommand{\twoline}[2]{#1\newline\hspace*{\fill}#2}
\begin{tabularx}{0.6\textwidth}{@{}ll>{\raggedright\arraybackslash}X@{}}
\hline\hline
Parameter & Symbol & Fiducial value \\   
\hline  
Birth spin period            & $P_0$          & $10$--$100$\,ms (uniform) \\  
Birth surface magnetic field & $B_0$          & \twoline{$10^{6}$--$10^{9}$\,T}{(log-uniform)} \\  
Minimum magnetic field       & $B_\mathrm{min}$ & $10^4$\,T \\  
Magnetic decay timescale     & $\tau$         & \twoline{$10^3$\,Myr before accretion;}{Eq.~(\ref{eq:tau_adaptive}) after} \\     
Magnetic mass-decay scale    & $\kappa$       & $0.15\,M_\odot$ \\ 
NS radius                    & $R_\mathrm{NS}$ & $9.74$\,km \\  
Accretion efficiency         & $\varepsilon$  & $1$ \\
Decay-time exponent          & $\eta$         & $1$ \\
CE spin-up and burial mass   & $\Delta M_\mathrm{NS}$\tablefootmark{a} & $0.04$--$0.1\,M_\odot$ \\
Mass retained in a merger    & $\Delta M_\mathrm{NS}$\tablefootmark{a} & $\leq0.1\,M_\odot$ \\
Magnetic inclination         & $\alpha$       & $0.5$\,rad\tablefootmark{b} \\  
Radio efficiency threshold\tablefootmark{c} & $\xi_\mathrm{max}$ & $0.01$ \\ 
\hline  
\end{tabularx}
\tablefoot{\tablefoottext{a}{In both rows $\Delta M_\mathrm{NS}$ denotes the mass used for field burial and spin-up. For a CE it is a fit, not a measurement of the change in NS mass (Sects.~\ref{sec:CE} and \ref{sec:mergers}).} \tablefoottext{b}{Fixed ($\approx29^\circ$); see Sect.~\ref{sec:disc_alpha}.} \tablefoottext{c}{Death lines and the radio-efficiency criterion are applied in post-processing, not in the \mocca run.}}
\end{table}

\begin{table*}[!htbp]
\caption{As Table~\ref{tab:pop_t100} at 0.1\,Gyr (snapshots at 100.6--101.8\,Myr, after the SG is added).}
\label{tab:pop_t001}
\centering
\setlength{\tabcolsep}{2pt}
\footnotesize
\begin{tabular}{lccccccccccc}
\hline\hline
 & \multicolumn{4}{c}{Cluster} & \multicolumn{3}{c}{Neutron stars} & \multicolumn{4}{c}{MSPs} \\
\cmidrule(lr){2-5} \cmidrule(lr){6-8} \cmidrule(lr){9-12}
Model & $N$ [$10^{5}$] & $f_\mathrm{b}$ & $M$ [$10^{5}$\,$\msun$] & $r_\mathrm{h}$ [pc] & $N_\mathrm{NS}$ & $N_\mathrm{esc}$ [$10^{3}$] & $N_\mathrm{prod}$ [$10^{3}$] & $N_\mathrm{MSP}$ & $N_\mathrm{radio}$ & $N_{<10}$ & $\nu_\mathrm{max}/P_\mathrm{min}$ [Hz/ms] \\
\hline
\mRef & $6.84^{6.98}_{6.80}$ & $0.47^{0.50}_{0.47}$ & $5.02^{5.07}_{4.97}$ & $2.79^{2.82}_{2.78}$ & $319^{329}_{301}$ & $3.52^{3.58}_{3.44}$ & $3.85^{3.90}_{3.74}$ & $18^{22}_{9}$ & $18^{22}_{9}$ & $2^{5}_{1}$ & $166$\,/\,$6.0^{9.6}_{5.5}$ \\
\mWo & $8.16^{8.20}_{8.05}$ & $0.36^{0.37}_{0.35}$ & $5.47^{5.48}_{5.45}$ & $1.18^{1.20}_{1.17}$ & $435^{452}_{427}$ & $3.87^{3.88}_{3.70}$ & $4.29^{4.33}_{4.13}$ & $29^{34}_{26}$ & $29^{34}_{26}$ & $6^{8}_{4}$ & $294$\,/\,$3.4^{6.0}_{2.0}$ \\
\mRg & $7.95^{7.97}_{7.82}$ & $0.46^{0.48}_{0.46}$ & $5.72^{5.73}_{5.70}$ & $3.46^{3.48}_{3.43}$ & $413^{443}_{408}$ & $3.92^{3.95}_{3.87}$ & $4.33^{4.37}_{4.29}$ & $20^{27}_{18}$ & $20^{27}_{18}$ & $4^{4}_{1}$ & $187$\,/\,$5.4^{7.0}_{3.2}$ \\
\mFb & $9.38^{9.45}_{9.31}$ & $0.10$ & $4.93^{4.96}_{4.91}$ & $2.85^{2.86}_{2.81}$ & $597^{600}_{553}$ & $4.26^{4.31}_{4.12}$ & $4.86^{4.91}_{4.67}$ & $21^{25}_{11}$ & $21^{25}_{11}$ & $0^{1}_{0}$ & $67$\,/\,$15^{18}_{5.5}$ \\
\mZlo & $6.9^{7.0}_{6.7}$ & $0.46^{0.51}_{0.46}$ & $4.98^{5.05}_{4.98}$ & $2.78^{2.81}_{2.74}$ & $390^{433}_{343}$ & $3.81^{3.83}_{3.73}$ & $4.17^{4.27}_{4.12}$ & $18^{23}_{14}$ & $18^{23}_{14}$ & $2^{4}_{0}$ & $164$\,/\,$6.1^{13}_{2.1}$ \\
\mZhi & $6.73^{6.79}_{6.71}$ & $0.46^{0.49}_{0.45}$ & $4.85^{4.90}_{4.79}$ & $2.69^{2.70}_{2.67}$ & $254^{291}_{231}$ & $3.15^{3.16}_{3.07}$ & $3.40^{3.46}_{3.30}$ & $13^{22}_{5}$ & $13^{22}_{5}$ & $1^{2}_{1}$ & $149$\,/\,$6.7^{9.8}_{5.3}$ \\
\mKick & $6.90^{6.96}_{6.80}$ & $0.47^{0.49}_{0.45}$ & $5.01^{5.06}_{4.97}$ & $2.80^{2.83}_{2.76}$ & $313^{321}_{305}$ & $3.53^{3.61}_{3.48}$ & $3.85^{3.92}_{3.79}$ & $15^{20}_{12}$ & $15^{20}_{12}$ & $1^{3}_{0}$ & $112$\,/\,$8.9^{13}_{4.0}$ \\
\mKap & $6.9^{7.0}_{6.8}$ & $0.49^{0.50}_{0.45}$ & $5.02^{5.08}_{4.97}$ & $2.80^{2.82}_{2.79}$ & $312^{321}_{304}$ & $3.52^{3.58}_{3.44}$ & $3.83^{3.91}_{3.74}$ & $18^{31}_{14}$ & $18^{31}_{14}$ & $7^{11}_{5}$ & $479$\,/\,$2.1^{2.3}_{1.7}$ \\
\mTau & $6.88^{6.96}_{6.80}$ & $0.47^{0.49}_{0.46}$ & $5.01^{5.07}_{4.97}$ & $2.79^{2.82}_{2.78}$ & $325^{335}_{290}$ & $3.54^{3.58}_{3.44}$ & $3.86^{3.90}_{3.73}$ & $12^{19}_{10}$ & $12^{19}_{10}$ & $1^{2}_{0}$ & $176$\,/\,$5.7^{12}_{2.9}$ \\
\mPo & $6.88^{7.00}_{6.81}$ & $0.47^{0.48}_{0.46}$ & $5.02^{5.07}_{4.98}$ & $2.80^{2.81}_{2.78}$ & $321^{331}_{298}$ & $3.51^{3.60}_{3.45}$ & $3.84^{3.93}_{3.76}$ & $7^{7}_{5}$ & $7^{7}_{5}$ & $1^{2}_{0}$ & $161$\,/\,$6.2^{11}_{5.6}$ \\
\mBo & $6.92^{7.01}_{6.86}$ & $0.46^{0.48}_{0.45}$ & $5.01^{5.07}_{4.98}$ & $2.78^{2.81}_{2.77}$ & $310^{330}_{304}$ & $3.49^{3.56}_{3.45}$ & $3.82^{3.90}_{3.76}$ & $0^{2}_{0}$ & $0^{2}_{0}$ & $0$ & $51$\,/\,$20^{22}_{18}{}^{\dagger}$ \\
\mWind & $6.88^{7.02}_{6.79}$ & $0.46^{0.50}_{0.45}$ & $5.02^{5.07}_{4.98}$ & $2.80^{2.81}_{2.78}$ & $314^{323}_{302}$ & $3.52^{3.58}_{3.44}$ & $3.84^{3.90}_{3.74}$ & $14^{21}_{10}$ & $14^{21}_{10}$ & $1^{2}_{0}$ & $163$\,/\,$6.1^{18}_{3.5}$ \\
\hline
\end{tabular}

\end{table*}

\begin{table*}[!htbp]
\caption{As Table~\ref{tab:pop_t100} at 1\,Gyr.}
\label{tab:pop_t010}
\centering
\setlength{\tabcolsep}{2pt}
\footnotesize
\begin{tabular}{lccccccccccc}
\hline\hline
 & \multicolumn{4}{c}{Cluster} & \multicolumn{3}{c}{Neutron stars} & \multicolumn{4}{c}{MSPs} \\
\cmidrule(lr){2-5} \cmidrule(lr){6-8} \cmidrule(lr){9-12}
Model & $N$ [$10^{5}$] & $f_\mathrm{b}$ & $M$ [$10^{5}$\,$\msun$] & $r_\mathrm{h}$ [pc] & $N_\mathrm{NS}$ & $N_\mathrm{esc}$ [$10^{3}$] & $N_\mathrm{prod}$ [$10^{3}$] & $N_\mathrm{MSP}$ & $N_\mathrm{radio}$ & $N_{<10}$ & $\nu_\mathrm{max}/P_\mathrm{min}$ [Hz/ms] \\
\hline
\mRef & $7.38^{7.41}_{7.24}$ & $0.23^{0.24}_{0.23}$ & $3.60^{3.64}_{3.53}$ & $4.75^{4.78}_{4.72}$ & $732^{760}_{726}$ & $6.06^{6.12}_{5.95}$ & $6.82^{6.86}_{6.71}$ & $13^{20}_{8}$ & $13^{20}_{7}$ & $2^{7}_{0}$ & $1653$\,/\,$0.60^{18}_{0.59}$ \\
\mWo & $8.29^{8.34}_{8.26}$ & $0.17$ & $3.81^{3.82}_{3.79}$ & $3.08^{3.16}_{3.06}$ & $948^{962}_{893}$ & $6.23^{6.33}_{6.18}$ & $7.15^{7.30}_{7.09}$ & $17^{32}_{12}$ & $17^{32}_{12}$ & $3^{6}_{1}$ & $1654$\,/\,$0.60^{2.4}_{0.54}$ \\
\mRg & $8.89^{8.90}_{8.88}$ & $0.26^{0.26}_{0.25}$ & $4.42^{4.44}_{4.41}$ & $5.95^{6.03}_{5.90}$ & $942^{961}_{900}$ & $6.47^{6.48}_{6.34}$ & $7.38^{7.43}_{7.31}$ & $20^{25}_{13}$ & $20^{25}_{13}$ & $3^{7}_{1}$ & $1656$\,/\,$0.60^{6.6}_{0.48}$ \\
\mFb & $8.64^{8.74}_{8.54}$ & $0.08$ & $3.57^{3.61}_{3.54}$ & $4.83^{4.87}_{4.77}$ & $924^{966}_{899}$ & $6.7^{6.8}_{6.6}$ & $7.7^{7.8}_{7.5}$ & $4^{8}_{2}$ & $4^{8}_{2}$ & $1^{1}_{0}$ & $324$\,/\,$3.1^{20}_{0.71}$ \\
\mZlo & $7.31^{7.37}_{7.21}$ & $0.24^{0.24}_{0.23}$ & $3.57^{3.63}_{3.54}$ & $4.73^{4.81}_{4.69}$ & $898^{937}_{807}$ & $6.56^{6.60}_{6.48}$ & $7.44^{7.51}_{7.38}$ & $18^{20}_{12}$ & $18^{19}_{12}$ & $2^{2}_{0}$ & $824$\,/\,$1.2^{14}_{0.47}$ \\
\mZhi & $7.33^{7.39}_{7.20}$ & $0.23^{0.24}_{0.23}$ & $3.58^{3.62}_{3.52}$ & $4.51^{4.54}_{4.50}$ & $637^{678}_{609}$ & $5.31^{5.37}_{5.28}$ & $5.95^{6.04}_{5.90}$ & $12^{15}_{11}$ & $12^{15}_{11}$ & $3^{3}_{1}$ & $1580$\,/\,$0.63^{1.1}_{0.50}$ \\
\mKick & $7.35^{7.41}_{7.25}$ & $0.23^{0.24}_{0.23}$ & $3.59^{3.62}_{3.54}$ & $4.75^{4.78}_{4.73}$ & $686^{708}_{679}$ & $6.15^{6.16}_{6.03}$ & $6.84^{6.85}_{6.73}$ & $10^{14}_{7}$ & $10^{14}_{7}$ & $0^{3}_{0}$ & $89$\,/\,$11^{22}_{0.53}$ \\
\mKap & $7.36^{7.43}_{7.24}$ & $0.23^{0.24}_{0.23}$ & $3.59^{3.63}_{3.54}$ & $4.75^{4.77}_{4.72}$ & $736^{755}_{735}$ & $6.07^{6.12}_{5.97}$ & $6.81^{6.86}_{6.71}$ & $67^{82}_{61}$ & $67^{82}_{60}$ & $48^{59}_{40}$ & $2236$\,/\,$0.45^{0.89}_{0.43}$ \\
\mTau & $7.35^{7.44}_{7.24}$ & $0.23^{0.24}_{0.23}$ & $3.58^{3.63}_{3.54}$ & $4.74^{4.78}_{4.70}$ & $750^{765}_{723}$ & $6.05^{6.12}_{5.99}$ & $6.82^{6.87}_{6.73}$ & $10^{13}_{6}$ & $10^{13}_{6}$ & $2^{3}_{0}$ & $1180$\,/\,$0.85^{22}_{0.57}$ \\
\mPo & $7.37^{7.42}_{7.25}$ & $0.23^{0.24}_{0.23}$ & $3.59^{3.64}_{3.54}$ & $4.74^{4.79}_{4.72}$ & $755^{758}_{722}$ & $6.08^{6.13}_{5.95}$ & $6.85^{6.87}_{6.68}$ & $12^{20}_{8}$ & $12^{20}_{8}$ & $2^{4}_{0}$ & $982$\,/\,$1.0^{15}_{0.53}$ \\
\mBo & $7.36^{7.42}_{7.25}$ & $0.23^{0.24}_{0.23}$ & $3.58^{3.64}_{3.54}$ & $4.74^{4.79}_{4.74}$ & $742^{750}_{723}$ & $6.06^{6.12}_{5.96}$ & $6.79^{6.88}_{6.71}$ & $2^{4}_{0}$ & $2^{4}_{0}$ & $1^{4}_{0}$ & $1087$\,/\,$0.92^{1.5}_{0.73}{}^{\dagger}$ \\
\mWind & $7.36^{7.41}_{7.25}$ & $0.24^{0.24}_{0.23}$ & $3.59^{3.63}_{3.54}$ & $4.76^{4.78}_{4.72}$ & $748^{770}_{728}$ & $6.09^{6.12}_{5.96}$ & $6.85^{6.86}_{6.70}$ & $10^{17}_{9}$ & $10^{16}_{9}$ & $2^{4}_{0}$ & $1523$\,/\,$0.66^{21}_{0.50}$ \\
\hline
\end{tabular}

\end{table*}

\begin{table*}[!htbp]
\caption{As Table~\ref{tab:pop_t100} at 2\,Gyr.}
\label{tab:pop_t020}
\centering
\setlength{\tabcolsep}{2pt}
\footnotesize
\begin{tabular}{lccccccccccc}
\hline\hline
 & \multicolumn{4}{c}{Cluster} & \multicolumn{3}{c}{Neutron stars} & \multicolumn{4}{c}{MSPs} \\
\cmidrule(lr){2-5} \cmidrule(lr){6-8} \cmidrule(lr){9-12}
Model & $N$ [$10^{5}$] & $f_\mathrm{b}$ & $M$ [$10^{5}$\,$\msun$] & $r_\mathrm{h}$ [pc] & $N_\mathrm{NS}$ & $N_\mathrm{esc}$ [$10^{3}$] & $N_\mathrm{prod}$ [$10^{3}$] & $N_\mathrm{MSP}$ & $N_\mathrm{radio}$ & $N_{<10}$ & $\nu_\mathrm{max}/P_\mathrm{min}$ [Hz/ms] \\
\hline
\mRef & $6.67^{6.72}_{6.52}$ & $0.21$ & $3.00^{3.02}_{2.95}$ & $5.51^{5.55}_{5.45}$ & $675^{704}_{664}$ & $6.12^{6.20}_{6.02}$ & $6.83^{6.87}_{6.71}$ & $11^{13}_{6}$ & $11^{13}_{6}$ & $0^{6}_{0}$ & $63$\,/\,$16^{21}_{0.58}$ \\
\mWo & $7.79^{7.86}_{7.75}$ & $0.15$ & $3.31^{3.34}_{3.30}$ & $3.68^{3.74}_{3.61}$ & $899^{926}_{856}$ & $6.28^{6.38}_{6.23}$ & $7.16^{7.32}_{7.10}$ & $13^{20}_{11}$ & $13^{19}_{11}$ & $2^{3}_{1}$ & $1296$\,/\,$0.77^{6.0}_{0.64}$ \\
\mRg & $8.86^{8.89}_{8.84}$ & $0.24^{0.24}_{0.23}$ & $4.06^{4.06}_{4.05}$ & $7.26^{7.34}_{7.12}$ & $923^{942}_{878}$ & $6.49^{6.51}_{6.37}$ & $7.39^{7.44}_{7.32}$ & $11^{18}_{9}$ & $10^{18}_{9}$ & $2^{4}_{1}$ & $1318$\,/\,$0.76^{9.1}_{0.51}$ \\
\mFb & $7.6^{7.8}_{7.5}$ & $0.07$ & $2.96^{3.02}_{2.93}$ & $5.69^{5.76}_{5.67}$ & $808^{868}_{806}$ & $6.85^{6.94}_{6.69}$ & $7.7^{7.8}_{7.5}$ & $2^{5}_{1}$ & $2^{4}_{1}$ & $1^{1}_{0}$ & $243$\,/\,$4.1^{24}_{0.75}$ \\
\mZlo & $6.66^{6.70}_{6.46}$ & $0.21$ & $3.02^{3.04}_{2.94}$ & $5.52^{5.61}_{5.45}$ & $819^{861}_{753}$ & $6.65^{6.69}_{6.57}$ & $7.46^{7.52}_{7.39}$ & $13^{15}_{8}$ & $13^{15}_{8}$ & $2^{2}_{0}$ & $196$\,/\,$5.1^{17}_{0.51}$ \\
\mZhi & $6.84^{6.89}_{6.71}$ & $0.21^{0.21}_{0.20}$ & $3.09^{3.12}_{3.04}$ & $5.09^{5.09}_{5.06}$ & $618^{651}_{562}$ & $5.36^{5.42}_{5.33}$ & $5.96^{6.05}_{5.90}$ & $10^{12}_{6}$ & $10^{12}_{6}$ & $2^{3}_{1}$ & $1652$\,/\,$0.61^{1.2}_{0.53}$ \\
\mKick & $6.68^{6.71}_{6.52}$ & $0.21$ & $3.00^{3.03}_{2.94}$ & $5.52^{5.56}_{5.46}$ & $631^{644}_{620}$ & $6.22^{6.23}_{6.09}$ & $6.85^{6.86}_{6.74}$ & $6^{9}_{2}$ & $5^{9}_{1}$ & $0^{2}_{0}$ & $65$\,/\,$15^{28}_{0.53}$ \\
\mKap & $6.70^{6.73}_{6.54}$ & $0.21$ & $3.01^{3.03}_{2.94}$ & $5.47^{5.54}_{5.46}$ & $683^{695}_{677}$ & $6.13^{6.18}_{6.02}$ & $6.82^{6.87}_{6.72}$ & $58^{65}_{54}$ & $57^{65}_{53}$ & $36^{43}_{35}$ & $2081$\,/\,$0.48^{0.96}_{0.47}$ \\
\mTau & $6.68^{6.75}_{6.52}$ & $0.21^{0.21}_{0.20}$ & $3.00^{3.04}_{2.93}$ & $5.52^{5.57}_{5.41}$ & $686^{722}_{662}$ & $6.11^{6.19}_{6.06}$ & $6.83^{6.88}_{6.74}$ & $4^{6}_{2}$ & $4^{6}_{2}$ & $1^{2}_{0}$ & $1091$\,/\,$0.92^{29}_{0.59}$ \\
\mPo & $6.70^{6.72}_{6.50}$ & $0.21$ & $3.01^{3.03}_{2.94}$ & $5.49^{5.58}_{5.43}$ & $676^{707}_{666}$ & $6.15^{6.21}_{6.01}$ & $6.86^{6.88}_{6.68}$ & $8^{16}_{3}$ & $8^{16}_{3}$ & $1^{4}_{0}$ & $266$\,/\,$3.8^{18}_{0.53}$ \\
\mBo & $6.68^{6.74}_{6.53}$ & $0.21$ & $3.00^{3.04}_{2.94}$ & $5.51^{5.57}_{5.42}$ & $686^{692}_{661}$ & $6.13^{6.20}_{6.03}$ & $6.80^{6.88}_{6.72}$ & $1^{2}_{0}$ & $1^{2}_{0}$ & $1^{1}_{0}$ & $1027$\,/\,$0.97^{3.7}_{0.80}{}^{\dagger}$ \\
\mWind & $6.67^{6.70}_{6.51}$ & $0.21$ & $3.00^{3.02}_{2.94}$ & $5.51^{5.59}_{5.43}$ & $684^{716}_{650}$ & $6.15^{6.20}_{6.01}$ & $6.86^{6.87}_{6.70}$ & $5^{14}_{4}$ & $5^{13}_{4}$ & $1^{3}_{0}$ & $1033$\,/\,$0.97^{25}_{0.53}$ \\
\hline
\end{tabular}

\end{table*}

\begin{table*}[!htbp]
\caption{As Table~\ref{tab:pop_t100} at 5\,Gyr.}
\label{tab:pop_t050}
\centering
\setlength{\tabcolsep}{2pt}
\footnotesize
\begin{tabular}{lccccccccccc}
\hline\hline
 & \multicolumn{4}{c}{Cluster} & \multicolumn{3}{c}{Neutron stars} & \multicolumn{4}{c}{MSPs} \\
\cmidrule(lr){2-5} \cmidrule(lr){6-8} \cmidrule(lr){9-12}
Model & $N$ [$10^{5}$] & $f_\mathrm{b}$ & $M$ [$10^{5}$\,$\msun$] & $r_\mathrm{h}$ [pc] & $N_\mathrm{NS}$ & $N_\mathrm{esc}$ [$10^{3}$] & $N_\mathrm{prod}$ [$10^{3}$] & $N_\mathrm{MSP}$ & $N_\mathrm{radio}$ & $N_{<10}$ & $\nu_\mathrm{max}/P_\mathrm{min}$ [Hz/ms] \\
\hline
\mRef & $4.9^{5.1}_{4.7}$ & $0.18$ & $2.09^{2.16}_{2.00}$ & $6.0^{6.2}_{5.9}$ & $566^{607}_{555}$ & $6.24^{6.32}_{6.11}$ & $6.83^{6.88}_{6.72}$ & $9^{12}_{5}$ & $2^{5}_{1}$ & $1^{3}_{0}$ & $177$\,/\,$5.7^{17}_{0.68}$ \\
\mWo & $6.66^{6.73}_{6.59}$ & $0.13^{0.13}_{0.12}$ & $2.66^{2.69}_{2.64}$ & $4.03^{4.23}_{4.01}$ & $832^{876}_{789}$ & $6.35^{6.43}_{6.31}$ & $7.17^{7.32}_{7.11}$ & $16^{18}_{12}$ & $7^{9}_{5}$ & $3^{6}_{2}$ & $1118$\,/\,$0.89^{2.0}_{0.72}$ \\
\mRg & $8.72^{8.78}_{8.66}$ & $0.21$ & $3.65^{3.67}_{3.63}$ & $9.4^{9.6}_{9.1}$ & $898^{918}_{847}$ & $6.53^{6.55}_{6.41}$ & $7.39^{7.46}_{7.33}$ & $11^{16}_{7}$ & $4^{7}_{1}$ & $3^{5}_{0}$ & $1168$\,/\,$0.86^{14}_{0.59}$ \\
\mFb & $5.1^{5.5}_{4.9}$ & $0.07$ & $1.93^{2.06}_{1.87}$ & $6.62^{6.66}_{6.43}$ & $629^{712}_{617}$ & $7.0^{7.1}_{6.9}$ & $7.7^{7.8}_{7.5}$ & $2^{3}_{1}$ & $1^{1}_{0}$ & $1^{1}_{0}$ & $153$\,/\,$6.5^{26}_{0.84}$ \\
\mZlo & $4.8^{5.1}_{4.5}$ & $0.18$ & $2.10^{2.19}_{1.97}$ & $6.30^{6.35}_{6.01}$ & $661^{714}_{628}$ & $6.79^{6.83}_{6.73}$ & $7.46^{7.52}_{7.40}$ & $10^{16}_{8}$ & $3^{6}_{1}$ & $2^{3}_{0}$ & $244$\,/\,$4.1^{19}_{0.59}$ \\
\mZhi & $5.46^{5.50}_{5.30}$ & $0.17$ & $2.33^{2.35}_{2.27}$ & $5.47^{5.52}_{5.40}$ & $539^{570}_{500}$ & $5.42^{5.52}_{5.40}$ & $5.97^{6.06}_{5.91}$ & $7^{13}_{6}$ & $3^{5}_{2}$ & $2^{3}_{1}$ & $1439$\,/\,$0.69^{1.5}_{0.62}$ \\
\mKick & $4.9^{5.1}_{4.7}$ & $0.18$ & $2.10^{2.15}_{2.02}$ & $6.1^{6.2}_{5.9}$ & $545^{549}_{528}$ & $6.32^{6.33}_{6.19}$ & $6.86^{6.87}_{6.75}$ & $4^{11}_{1}$ & $1^{7}_{0}$ & $0^{4}_{0}$ & $54$\,/\,$18^{30}_{0.60}$ \\
\mKap & $4.99^{5.04}_{4.77}$ & $0.18$ & $2.13^{2.14}_{2.04}$ & $6.07^{6.10}_{5.97}$ & $589^{603}_{581}$ & $6.24^{6.28}_{6.13}$ & $6.83^{6.88}_{6.73}$ & $50^{53}_{36}$ & $47^{51}_{35}$ & $30^{33}_{25}$ & $1759$\,/\,$0.57^{1.1}_{0.55}$ \\
\mTau & $5.02^{5.10}_{4.76}$ & $0.18$ & $2.14^{2.17}_{2.03}$ & $6.04^{6.14}_{5.88}$ & $585^{632}_{559}$ & $6.21^{6.31}_{6.17}$ & $6.83^{6.90}_{6.75}$ & $2^{5}_{0}$ & $2^{5}_{0}$ & $1^{2}_{0}$ & $1099$\,/\,$0.91^{4.3}_{0.67}{}^{\dagger}$ \\
\mPo & $4.98^{5.07}_{4.68}$ & $0.18$ & $2.12^{2.15}_{2.01}$ & $6.1^{6.2}_{5.9}$ & $575^{598}_{549}$ & $6.26^{6.33}_{6.13}$ & $6.87^{6.88}_{6.69}$ & $7^{14}_{5}$ & $2^{6}_{1}$ & $1^{3}_{1}$ & $308$\,/\,$3.3^{9.4}_{0.61}$ \\
\mBo & $5.0^{5.1}_{4.7}$ & $0.18$ & $2.13^{2.18}_{2.01}$ & $6.0^{6.2}_{5.8}$ & $584^{614}_{555}$ & $6.23^{6.31}_{6.16}$ & $6.81^{6.89}_{6.73}$ & $1^{1}_{0}$ & $1^{1}_{0}$ & $1^{1}_{0}$ & $871$\,/\,$1.1^{6.0}_{0.89}{}^{\dagger}$ \\
\mWind & $4.9^{5.1}_{4.6}$ & $0.18$ & $2.08^{2.15}_{1.99}$ & $6.1^{6.3}_{5.9}$ & $576^{619}_{545}$ & $6.25^{6.32}_{6.13}$ & $6.87^{6.88}_{6.71}$ & $4^{9}_{3}$ & $0^{4}_{0}$ & $0^{2}_{0}$ & $51$\,/\,$19^{26}_{0.79}$ \\
\hline
\end{tabular}

\end{table*}

\begin{table*}[!htbp]
\caption{Cumulative number of NSs that have escaped up to each age, $N_\mathrm{esc}$ (all escape routes), and their fraction of the NSs produced up to that age, $f_\mathrm{esc}$. Notation as in Table~\ref{tab:pop_t100}; a dagger marks ages that some seeds of the model did not reach because the cluster had dissolved.}
\label{tab:escapers}
\centering
\setlength{\tabcolsep}{3pt}
\small
\begin{tabular}{lcccccccccc}
\hline\hline
 & \multicolumn{2}{c}{0.1\,Gyr} & \multicolumn{2}{c}{1\,Gyr} & \multicolumn{2}{c}{2\,Gyr} & \multicolumn{2}{c}{5\,Gyr} & \multicolumn{2}{c}{10\,Gyr} \\
\cmidrule(lr){2-3} \cmidrule(lr){4-5} \cmidrule(lr){6-7} \cmidrule(lr){8-9} \cmidrule(lr){10-11}
Model & $N_\mathrm{esc}$ [$10^3$] & $f_\mathrm{esc}$ [\%] & $N_\mathrm{esc}$ [$10^3$] & $f_\mathrm{esc}$ [\%] & $N_\mathrm{esc}$ [$10^3$] & $f_\mathrm{esc}$ [\%] & $N_\mathrm{esc}$ [$10^3$] & $f_\mathrm{esc}$ [\%] & $N_\mathrm{esc}$ [$10^3$] & $f_\mathrm{esc}$ [\%] \\
\hline
\mRef & $3.52^{3.58}_{3.44}$ & $92^{92}_{91}$ & $6.06^{6.12}_{5.95}$ & $89$ & $6.12^{6.20}_{6.02}$ & $90$ & $6.24^{6.32}_{6.11}$ & $92^{92}_{91}$ & $6.36^{6.42}_{6.21}$ & $93^{94}_{92}$ \\
\mWo & $3.87^{3.88}_{3.70}$ & $90^{90}_{89}$ & $6.23^{6.33}_{6.18}$ & $87$ & $6.28^{6.38}_{6.23}$ & $87^{88}_{87}$ & $6.35^{6.43}_{6.31}$ & $88^{89}_{88}$ & $6.41^{6.49}_{6.35}$ & $89^{89}_{88}$ \\
\mRg & $3.92^{3.95}_{3.87}$ & $90^{91}_{90}$ & $6.47^{6.48}_{6.34}$ & $87^{88}_{87}$ & $6.49^{6.51}_{6.37}$ & $88^{88}_{87}$ & $6.53^{6.55}_{6.41}$ & $88^{88}_{87}$ & $6.55^{6.57}_{6.44}$ & $88^{89}_{88}$ \\
\mFb & $4.26^{4.31}_{4.12}$ & $88$ & $6.7^{6.8}_{6.6}$ & $88^{88}_{87}$ & $6.85^{6.94}_{6.69}$ & $89$ & $7.0^{7.1}_{6.9}$ & $92^{92}_{91}$ & $7.3^{7.4}_{7.2}{}^{\dagger}$ & $95^{95}_{93}{}^{\dagger}$ \\
\mZlo & $3.81^{3.83}_{3.73}$ & $91^{92}_{90}$ & $6.56^{6.60}_{6.48}$ & $88^{89}_{87}$ & $6.65^{6.69}_{6.57}$ & $89^{90}_{88}$ & $6.79^{6.83}_{6.73}$ & $91^{91}_{90}$ & $6.92^{6.98}_{6.86}$ & $93^{93}_{92}$ \\
\mZhi & $3.15^{3.16}_{3.07}$ & $93^{93}_{92}$ & $5.31^{5.37}_{5.28}$ & $89$ & $5.36^{5.42}_{5.33}$ & $90^{90}_{89}$ & $5.42^{5.52}_{5.40}$ & $91^{91}_{90}$ & $5.49^{5.57}_{5.46}$ & $92^{92}_{91}$ \\
\mKick & $3.53^{3.61}_{3.48}$ & $92$ & $6.15^{6.16}_{6.03}$ & $90$ & $6.22^{6.23}_{6.09}$ & $91^{91}_{90}$ & $6.32^{6.33}_{6.19}$ & $92$ & $6.39^{6.42}_{6.30}$ & $93^{94}_{93}$ \\
\mKap & $3.52^{3.58}_{3.44}$ & $92$ & $6.07^{6.12}_{5.97}$ & $89$ & $6.13^{6.18}_{6.02}$ & $90$ & $6.24^{6.28}_{6.13}$ & $91$ & $6.34^{6.38}_{6.23}$ & $93^{93}_{92}$ \\
\mTau & $3.54^{3.58}_{3.44}$ & $92^{92}_{91}$ & $6.05^{6.12}_{5.99}$ & $89$ & $6.11^{6.19}_{6.06}$ & $90^{90}_{89}$ & $6.21^{6.31}_{6.17}$ & $91^{92}_{91}$ & $6.29^{6.41}_{6.28}$ & $93^{93}_{92}$ \\
\mPo & $3.51^{3.60}_{3.45}$ & $92^{92}_{91}$ & $6.08^{6.13}_{5.95}$ & $89$ & $6.15^{6.21}_{6.01}$ & $90$ & $6.26^{6.33}_{6.13}$ & $92^{92}_{91}$ & $6.35^{6.41}_{6.23}$ & $93^{93}_{92}$ \\
\mBo & $3.49^{3.56}_{3.45}$ & $92^{92}_{91}$ & $6.06^{6.12}_{5.96}$ & $89$ & $6.13^{6.20}_{6.03}$ & $90$ & $6.23^{6.31}_{6.16}$ & $91^{92}_{91}$ & $6.33^{6.39}_{6.25}$ & $93^{93}_{92}$ \\
\mWind & $3.52^{3.58}_{3.44}$ & $92^{92}_{91}$ & $6.09^{6.12}_{5.96}$ & $89$ & $6.15^{6.20}_{6.01}$ & $90^{90}_{89}$ & $6.25^{6.32}_{6.13}$ & $91^{92}_{91}$ & $6.35^{6.43}_{6.23}$ & $93^{94}_{92}$ \\
\hline
\end{tabular}

\end{table*}

%%%%%%%%%%%%%%%%%%%%%%%%%%%%%%%%%%%%%%%%%%%%%%%%%%%%%%%%%%%%%%%%%%%%%%%%%%%

\begin{figure*}[!htbp]
\section{Additional figures} \label{app:figs}
\centering
\includegraphics[width=\textwidth]{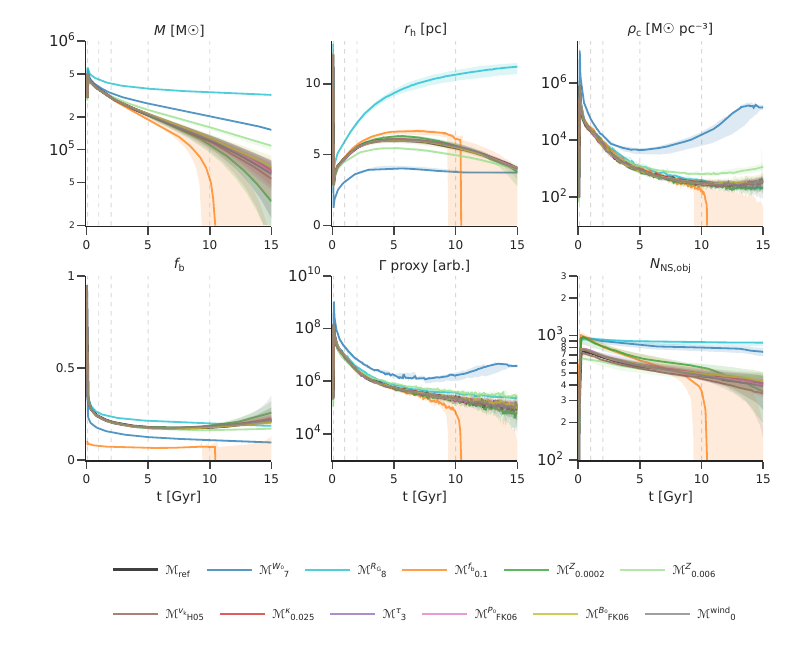}
\caption{Cluster evolution of all models: bound mass $M$, 3D half-mass radius $r_\mathrm{h}$, central density $\rho_\mathrm{c}$, binary fraction $f_\mathrm{b}=N_\mathrm{bin}/N$, relative encounter-rate proxy $\Gamma\propto\rho_\mathrm{c}^2 r_\mathrm{c}^3/\sigma_\mathrm{c}$ \citep{VerbuntHut8701,Bahramian1304} and number of bound objects (single stars or binaries) that contain an NS, $N_\mathrm{NS,obj}$. Lines: median over seeds (thick: \mRef); bands: full range. Dissolved seeds count as zero (drawn at the bottom of the logarithmic panels), so that the median and the band include all seeds; curves end at 15\,Gyr or when the last seed of a model dissolves. $\rho_\mathrm{c}$ and $\Gamma$ are running medians over 31 outputs ($\sim57$--$324$\,Myr). Vertical lines: ages of the population tables (Table~\ref{tab:pop_t100} and Appendix~\ref{app:tables}). Before 0.1\,Gyr all quantities refer to the FG only.}
\label{fig:cluster}
\end{figure*}

\begin{figure*}[!htbp]
\centering
\includegraphics[width=0.85\textwidth]{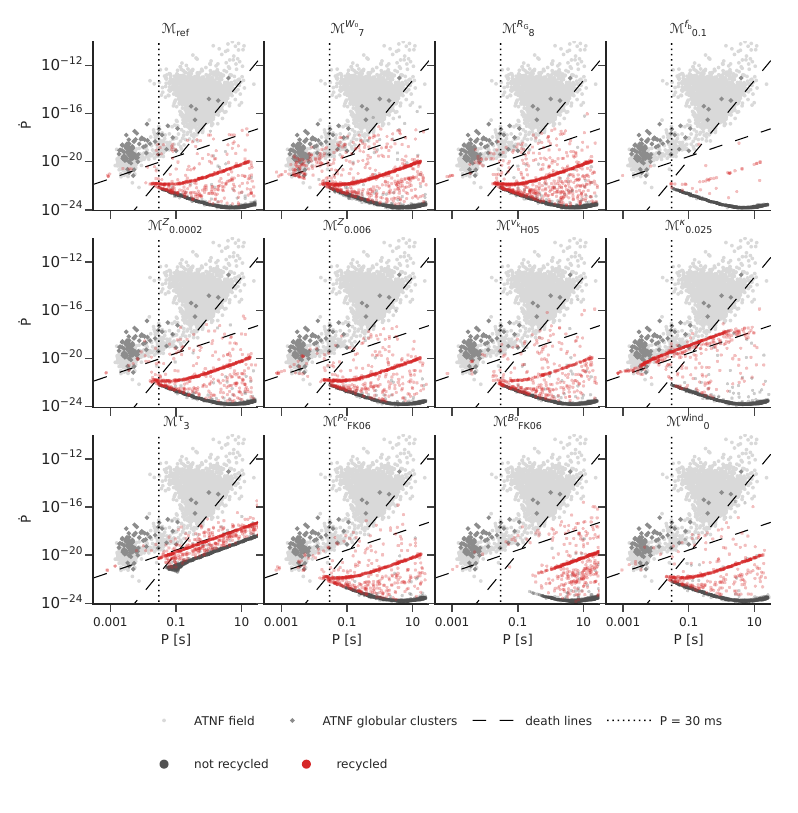}
\caption{As Fig.~\ref{fig:ppdot_ref} at 10\,Gyr for all models (\mFb: shortly before dissolution).}
\label{fig:ppdot_models}
\end{figure*}

\begin{figure*}[!htbp]
\centering
\includegraphics[width=\textwidth]{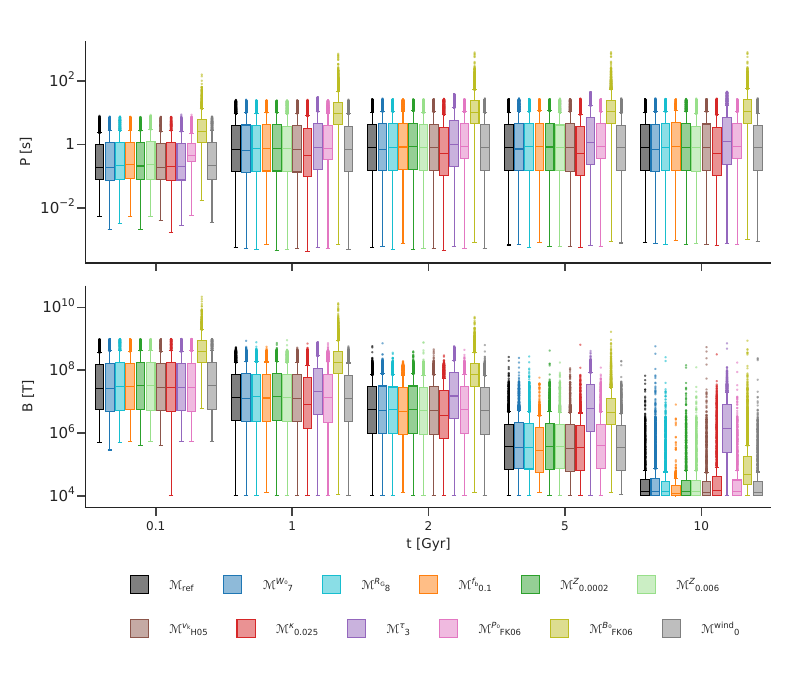}
\caption{Distributions of $P$ (top) and $B$ (bottom) of all bound NSs at the five ages for all models (seeds combined). Boxes show the median and quartiles, whiskers extend to the most extreme values within 1.5 times the interquartile range, and points beyond them are shown individually.}
\label{fig:boxes}
\end{figure*}

\begin{figure*}[!htbp]
\centering
\includegraphics[width=\textwidth]{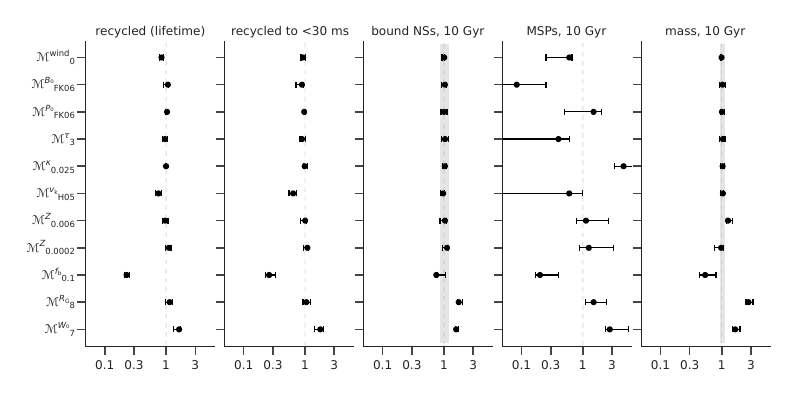}
\caption{Response of the recycled NSs (lifetime), the NSs recycled to $P<30$\,ms, and the bound NSs, MSPs and mass at 10\,Gyr to each input, as the ratio variant/\mRef\ for the same seed. Dots: median over seeds; bars: range. Grey band (bound NSs and mass only): range of the variants that share the initial model of \mRef\ (\mKick\ and the pulsar-physics variants), i.e.\ the stochastic noise of cluster-level quantities.}
\label{fig:sensitivity}
\end{figure*}
\end{appendix}

\end{document}